\documentclass[%
twocolumn,
superscriptaddress,
amsmath,amssymb,
aps,prx,
]{revtex4-2}
\usepackage{tabularx}
\usepackage{multirow}
\usepackage{amssymb,amsmath}
\usepackage[version=4]{mhchem}
\usepackage{braket}
\usepackage[dvipsnames]{xcolor}
\usepackage{graphicx} 
\usepackage{subfig}
\usepackage{wrapfig}
\usepackage{dcolumn} 
\usepackage{bm} 
\usepackage{verbatim}
\usepackage{tikz}
\usetikzlibrary{arrows.meta, positioning, shapes.geometric, decorations.pathmorphing, decorations.markings}

\usepackage[colorlinks=true,
            linkcolor=blue,
	        citecolor=blue,
	        urlcolor=blue]{hyperref}

\newcommand{\units}{Dipartimento di Fisica, Universit\`a di Trieste, I-34151 Trieste, Italy}
\newcommand{\sissa}{Scuola Internazionale Superiore di Studi Avanzati (SISSA), I-34136 Trieste, Italy} 
\newcommand{\theos}{Theory and Simulation of Materials (THEOS), and National Centre for Computational Design and Discovery of Novel Materials (MARVEL), \'Ecole Polytechnique F\'ed\'erale de Lausanne, CH-1015 Lausanne, Switzerland}
\newcommand{\psiaffil}{PSI Center for Scientific Computing, Theory and Data, 5232 Villigen PSI, Switzerland}
\newcommand{\cnr}{Istituto Nanoscienze – CNR, S3, Via G. Campi 213/A, Modena, Italy}
\newcommand{\camb}{Theory of Condensed Matter, Cavendish Laboratory, University of Cambridge, Cambridge CB3 0US, United Kingdom}

\begin{document}
\title{Multiscale First-Principles Framework for Superconductivity at Finite Temperature}
\author{Mitra Dowlatabadi}
\email{mitra.dowlatabadi@phd.units.it}
\affiliation{\units}
\author{Nicolas Baù}
\affiliation{\units}
\affiliation{\sissa}
\author{Junfeng Qiao}
\affiliation{\psiaffil}
\author{Andrea Ferretti}
\affiliation{\cnr}
\author{Nicola Marzari}
\affiliation{\camb}
\affiliation{\theos}
\affiliation{\psiaffil}
\author{Antimo Marrazzo}
\email{amarrazz@sissa.it}
\affiliation{\sissa}

\date{December 26, 2026}

\begin{abstract}
Predictive simulations of superconducting heterostructures require reconciling mesoscopic length scales and sub-meV energy resolution with an atomistic description of interfacial electronic structure. Here, we develop a scalable first-principles framework for finite-temperature superconductivity that exploits the exponential localization of Wannier functions to integrate density-functional theory, pairing interactions coarse-grained from Migdal–Eliashberg theory, self-consistent Bogoliubov–de Gennes calculations, and real-space dynamical embedding. This approach enables atomistic simulations of strongly hybridized interfaces coupled to macroscopic superconducting substrates. After validating the method for bulk Nb, we investigate the superconducting proximity effect in heterostructures between Nb and the topological insulator Bi$_2$Te$_3$. We resolve the spatial evolution of induced singlet and triplet correlations and identify distinct superconducting energy scales consistent with the different effective couplings of bulk-derived and topological surface states to the parent superconductor. We further demonstrate that the emergence of extended electronic states upon electron doping can enhance by orders of magnitude proximity-induced superconducting correlations and associated energy scales. Comparison with tunneling spectroscopy experiments provides microscopic insight into the interplay between carrier density, interfacial electronic structure, and thermal broadening in determining the observed superconducting signatures. Our framework extends the reach of microscopic theories of superconductivity to complex heterostructures, enabling predictive, self-consistent simulations across disparate length and energy scales.
\end{abstract}


\maketitle

\section{Introduction}
The superconducting proximity effect (SPE) arises when electronic coupling to a superconductor (SC) induces superconducting pair correlations in an adjacent nonsuperconducting material, even in the absence of a local pairing interaction. Early experimental evidence of the SPE was reported by Meissner, who observed that contact with superconducting tin substantially modifies the electrical transport properties of adjacent normal metals, suggesting the penetration of superconducting correlations beyond the superconducting region~\cite{Meissner_Hans}. At the microscopic level, Andreev reflection plays a central role in the SPE, leading to modifications of the density of states (DOS) and phase-coherent transport properties of the normal material~\cite{andreev_1964,Pannetier_2000}. In Josephson junctions with nonsuperconducting weak links, these proximity-induced correlations mediate coherent coupling between the superconducting electrodes, enabling a dissipationless current controlled by their superconducting phase difference~\cite{volkov_physica1995}.

In recent years, the SPE has become central to engineering topological superconductivity, where superconducting correlations combined with suitable spin-orbit-coupled electronic states can give rise to nontrivial quantum phases. Topological superconductors (TSCs) are characterized
by nontrivial bulk topological invariants that distinguish
them from conventional SCs. Depending on their topology, these systems can host Majorana zero modes, which are zero-energy quasiparticle excitations that are their own particle-hole conjugates and can be localized at boundaries or defects. Their non-Abelian exchange statistics make them particularly attractive for fault-tolerant quantum computation~\cite{beenakker2013search,sarma_npj2015,yazdani_science2023}.

One approach to engineering topological superconductivity is to couple conventional SCs to materials with strong spin-orbit coupling, particularly those exhibiting spin-momentum locking~\cite{Alicea_2012}. Fu and Kane showed that inducing $s$-wave pairing in the surface states of a three-dimensional topological insulator (TI) gives rise to an effective two-dimensional superconducting state that supports Majorana zero modes localized at vortex cores~\cite{fu_prl2008}.

From a theoretical perspective, the SPE in SC/TI heterostructures has been studied at different levels of microscopic detail. Early theoretical studies employed effective Bogoliubov-de Gennes (BdG) Hamiltonians, in which superconductivity is introduced through a phenomenological pairing term~\cite{fu_prl2008} or determined self-consistently from a parametrized pairing interaction ~\cite{Lababidi2011}. However, introducing a pairing term alone does not capture the full effect of electronic coupling across the interface. In Green's function approaches, the degrees of freedom of the SC are integrated out, giving rise to a frequency-dependent self-energy containing both normal and anomalous components~\cite{miller_pr1968,stanescu_prb_2010,sau_prb2010,potter_prb2011}. This treatment accounts for both induced pairing and the renormalization of the normal-state electronic structure, which is particularly important at strongly hybridized interfaces. Nevertheless, these approaches generally rely on simplified electronic structure or phenomenological superconducting parameters. Intermediate approaches combine a first-principles description of the normal-state electronic structure with a phenomenological treatment of proximity-induced superconductivity~\cite{hu_npj2025},
in which the spatial decay of the induced gap is parametrized~\cite{silvert_1975}. Related approaches employ Wannier-based normal-state
Hamiltonians combined with empirical superconducting pairing terms~\cite{chen_arxiv2025}.

A more microscopic description of the proximity effect is provided by superconducting density-functional theory (SCDFT), in which the Kohn--Sham equations are generalized to a BdG form and superconductivity is treated self-consistently through functionals of both the charge and anomalous densities~\cite{Oliveira1988, luders_prb2005, marques_prb2005, linscheid_prb2015A, linscheid_prb2015B}. SCDFT has been successfully applied to a wide range of bulk SCs, yielding critical temperatures and superconducting gaps in excellent agreement with experiments~\cite{Sanna2020}.
In practical applications to superconducting
heterostructures, however, the pairing interaction is
often approximated by a local form with phenomenological
coupling parameters~\cite{suvasini_prb1993,russmann_prb2022,
russmann_arxiv2022,russmann_prr2023,reho_prb2024} or the pairing potential is specified empirically~\cite{reho_prb2024,reho_prb2026}.
The reliance on phenomenological parameters can limit
the predictive power of these approaches, particularly
when experimental data are unavailable. Furthermore, even within these approximations,
the characteristic length and energy scales of
superconductivity pose substantial computational
challenges for the treatment of realistic heterostructures. Proximity-induced correlations can extend over tens to hundreds of nanometers~\cite{Gueron1996, Pannetier_2000}, requiring supercells much larger than those that can be treated explicitly using conventional first-principles methods, while resolving superconducting properties at the meV scale demands dense reciprocal-space sampling. For large heterostructures, the need to describe both the electronic structure and superconducting pairing
of the entire system within a single SCDFT framework further limits its flexibility and scalability. Similar, and potentially more severe, computational challenges affect alternative first-principles approaches to superconductivity, such as many-body perturbation theory (MBPT) within the anisotropic Migdal-Eliashberg (ME) approximation~\cite{margine_prb_2013,
giustino_rmp_2017,Sanna2020}. These limitations motivate the present development of a multiscale approach in which the normal electronic structure, the microscopic pairing interaction and the spatially extended superconducting state can be treated with different levels of theory.

To this end, a real-space Green's-function embedding theory of the SPE has recently been developed~\cite{bau_prr_2026}. Green's-function embedding allows a finite region of interest to be treated explicitly, while the influence of its environment is incorporated through an energy-dependent embedding self-energy~\cite{martin2016interacting,Ferretti2024}. In superconducting heterostructures, this self-energy comprises both normal and anomalous components, capturing electronic renormalization and proximity-induced superconducting correlations on an equal footing~\cite{bau_prr_2026}. A key advantage of the embedding framework is its flexibility in combining different first-principles approaches, including SCDFT and MBPT, to describe individual subsystems and physical processes at the appropriate level of theory. In conjunction with Wannier-based Hamiltonians and recursive Green's-function techniques~\cite{Nardelli1999,Calzolari2004,lee2005band}, it enables access to local spectral properties over mesoscopic distances without explicitly simulating the entire heterostructure. For weakly hybridized interfaces, the constituent materials can be treated largely independently, substantially reducing the computational cost. Strong interfacial hybridization, however, can lead to substantial electronic reconstruction, including charge transfer and band bending, necessitating a self-consistent treatment of an explicit interfacial region comprising both materials~\cite{bau_prr_2026}. While real-space embedding alleviates the computational burden by reducing the spatial extent of the system that must be treated explicitly, the first-principles description of superconductivity within this region remains a formidable challenge. Overcoming this limitation requires a scalable approach that incorporates microscopic pairing interactions into self-consistent atomistic simulations of strongly hybridized superconducting interfaces.

Here, we address this challenge by developing a scalable first-principles framework that solves the BdG equations self-consistently in a basis of localized Wannier functions (WFs)~\cite{Marzari1997, marzari_prb2012,marrazzo_rmp_2024}. The normal-state Hamiltonian is obtained from density-functional theory (DFT), while the effective pairing interaction is determined by coarse-graining the superconducting pairing potential obtained from first-principles ME calculations. By approximating the effective pairing interaction as local in the Wannier representation, our method enables computationally efficient, self-consistent simulations of strongly hybridized superconducting heterostructures. Combining this Wannier--BdG framework with real-space dynamical embedding theory~\cite{bau_prr_2026} enables us to capture the microscopic complexity of realistic interfaces while accounting for the mesoscopic length scales of the SPE and avoiding artificial finite-size effects associated with finite-slab simulations. Importantly, the formalism operates at finite temperature, enabling first-principles predictions of temperature-dependent superconducting properties---including pairing potentials, anomalous correlations, quasiparticle spectra, and critical temperatures---and the direct comparison with experiments.

We validate the method for bulk \ce{Nb} and demonstrate its predictive capabilities for \ce{Nb}/\ce{Bi2Te3} heterostructures, where superconductivity is induced in the spin-momentum-locked surface states of a TI. By systematically investigating electron doping in \ce{Bi2Te3},
we quantify its influence on the induced superconducting
correlations and examine how variations in carrier
concentration may contribute to the differences in the induced superconducting gaps observed experimentally
~\cite{Zang_nanolett_2021,Hlevyack_nanolett_2025}. The present framework connects microscopic electron-phonon pairing with spatially inhomogeneous superconductivity, enabling quantitative comparisons with experiments in realistic superconducting heterostructures.

\section{FIRST-PRINCIPLES WANNIER-BOGOLIUBOV-DE GENNES FRAMEWORK}

We describe superconductivity within a self-consistent
BdG mean-field framework formulated in the Wannier
representation, where both the normal-state Hamiltonian
and the superconducting pairing are expressed in a
basis of WFs. Starting from the mean-field superconducting Hamiltonian we apply the Bogoliubov transformation and Nambu spinor notation
$\Psi_n(\mathbf{k}) =
[u_n^T(\mathbf{k}),v_n^T(\mathbf{k})]^T$,
where $u_n(\mathbf{k})$ and $v_n(\mathbf{k})$ are
the particle and hole components of the Bogoliubov quasiparticle
wave function, respectively, with elements
$u_n^{as}(\mathbf{k})$ and $v_n^{as}(\mathbf{k})$
labeled by the Wannier orbital $a$ and spin
$s\in\{\uparrow,\downarrow\}$. Throughout this formulation, we assume that the WFs can be labeled by their orbital character and spin projection along a common quantization axis~
\footnote{This encompasses both collinear calculations,
such as those performed in the absence of spin-orbit
coupling, and noncollinear calculations in which the
spin expectation values of the WFs are aligned along
a common axis, with or without an explicit constraint
imposed during the construction of the WFs.}.
The BdG equations read
\begin{equation}
\begin{pmatrix}
H_{\mathrm{NS}}(\mathbf{k}) & \Delta(\mathbf{k}) \\
\Delta^\dagger(\mathbf{k}) &
-H_{\mathrm{NS}}^*(-\mathbf{k})
\end{pmatrix}
\Psi_n(\mathbf{k})
=
E_n(\mathbf{k})\Psi_n(\mathbf{k}),
\label{eq:bdg}
\end{equation}
where $E_n(\mathbf{k})$ denotes the quasiparticle
energy. Both the normal-state Hamiltonian
$H_{\mathrm{NS}}(\mathbf{k})$, measured relative to
the chemical potential, and the pairing potential
$\Delta(\mathbf{k})$ are matrices in the combined
orbital and spin space, with matrix elements
$H_{\mathrm{NS},ab}^{s_1s_2}(\mathbf{k})$ and
$\Delta_{ab}^{s_1s_2}(\mathbf{k})$, respectively.

Assuming that interorbital pair scattering can be
neglected, the pairing potential is self-consistently
related to the microscopic interaction $V$ and the
anomalous density $\chi$ by
\begin{equation}
\Delta^{s_1 s_2}_{ab}(\mathbf{k})
=
-\frac{1}{N_{\mathbf{k}}}
\sum_{\mathbf{k}'}
\sum_{s_3 s_4}
V^{s_1 s_2 s_3 s_4}_{ab}(\mathbf{k},\mathbf{k}')
\chi^{s_3 s_4}_{ab}(\mathbf{k}'),
\label{eq:gap_spin_full}
\end{equation}
where \(N_{\mathbf{k}}\) is the number of \(k\)-points sampling the Brillouin zone (BZ). The pairing interaction 
\(V_{ab}^{\,s_1 s_2 s_3 s_4}(\mathbf{k},\mathbf{k}')\) describes the scattering of two electrons between \(\mathbf{k}'\) and \(\mathbf{k}\) within the same orbital pair $(a,b)$. The anomalous density is evaluated from the BdG eigenvectors as
\begin{equation}
\chi_{ab}^{s_3 s_4}(\mathbf{k})
= \frac{1}{2}
\sum_n
u_n^{a s_3}(\mathbf{k})\,
v_n^{b s_4 *}(\mathbf{k})\,
\tanh\!\left(\frac{E_n(\mathbf{k})}{2k_B T}\right),
\label{eq:chi_k}
\end{equation}
where the sum runs over all the BdG quasiparticle energies. 

We express Eq.~\eqref{eq:gap_spin_full} on a basis of Pauli matrices
\(S^{(j)}=\sigma_j i\sigma_2\) (\(j=0,1,2,3\)), where \(j=0\) denotes the singlet and \(j=1,2,3\) the three triplet components:
\begin{equation}
\begin{aligned}
\Delta_{ab}^{s_1s_2}(\mathbf{k})
&=
\sum_{j=0}^{3}
\Delta_{ab}^{(j)}(\mathbf{k})
S_{s_1s_2}^{(j)},\\
\chi_{ab}^{s_1s_2}(\mathbf{k})
&=
\sum_{j=0}^{3}
\chi_{ab}^{(j)}(\mathbf{k})
S_{s_1s_2}^{(j)}.
\end{aligned}
\label{eq:spin_decomposition}
\end{equation}
Similarly, the interaction can be expanded as
\begin{equation}
\begin{aligned}
&V_{ab}^{s_1s_2s_3s_4}(\mathbf{k},\mathbf{k}')
=
\frac{1}{2}
\sum_{i,j=0}^{3}
V_{ab}^{(ij)}(\mathbf{k},\mathbf{k}')
S_{s_1s_2}^{(i)}
S_{s_3s_4}^{(j)*},
\end{aligned}
\label{eq:interaction_spin_decomposition}
\end{equation}
and exploiting the orthogonality between Pauli matrices,
$\mathrm{Tr}[S^{(i)\dagger}S^{(j)}]=2\delta_{ij}$,
Eq.~\eqref{eq:gap_spin_full} becomes
\begin{equation}
\Delta^{(i)}_{ab}(\mathbf{k})
=
-\frac{1}{N_{\mathbf{k}}}\sum_j
\sum_{\mathbf{k}'}
V^{(ij)}_{ab}(\mathbf{k},\mathbf{k}')
\chi^{(j)}_{ab}(\mathbf{k}').
\label{eq:gap_su2}
\end{equation}

Assuming that the pairing interaction is invariant under spin rotations, the singlet and triplet channels decouple. In this case, the interaction is diagonal in the singlet-triplet basis, with
$V_{ab}^{(00)}=V_{ab}^{(s)}$ and
$V_{ab}^{(ij)}=V_{ab}^{(t)}\delta_{ij}$
for $i,j=1,2,3$, while the mixed singlet-triplet terms vanish. The self-consistency equation then reduces to
\begin{equation}
\Delta^{(j)}_{ab}(\mathbf{k})
=
-\frac{1}{N_{\mathbf{k}}}
\sum_{\mathbf{k}'}
V^{(j)}_{ab}(\mathbf{k},\mathbf{k}')
\chi^{(j)}_{ab}(\mathbf{k}').
\label{eq:gap_decoupled}
\end{equation}

For phonon-mediated superconductivity, we restrict the quasiparticle contributions to the anomalous density to a finite energy window around the Fermi level, defined by the Debye energy cutoff $\omega_D$. Following the approach of Ref.~\cite{Shanenko2007}, we evaluate the normal-state energy associated with each BdG quasiparticle state as
\begin{equation}
\xi_n(\mathbf{k})
=
u_n^\dagger(\mathbf{k})
H_{\mathrm{NS}}(\mathbf{k})
u_n(\mathbf{k})+
v_n^\dagger(\mathbf{k})
H_{\mathrm{NS}}^*(-\mathbf{k})
v_n(\mathbf{k}).
\label{eq:normal_energy}
\end{equation}
Only quasiparticle states satisfying $|\xi_n(\mathbf{k})|\leq\omega_D$ contribute to
the anomalous density in Eq.~\eqref{eq:chi_k}.

To obtain a computationally efficient description of superconductivity, we further assume that the pairing interaction can be approximated by a constant in momentum space within this narrow energy window around the Fermi level
\begin{equation}
V^{(j)}_{ab}(\mathbf{k},\mathbf{k}')
\approx V^{(j)}_{ab}.
\label{eq:V_constant}
\end{equation}
Within the constant-interaction approximation, the pairing potential becomes momentum independent. Retaining only intra-orbital pairing terms, $a=b$,
Eq.~\eqref{eq:gap_decoupled} simplifies to
\begin{equation}
\Delta^{(j)}_a
=
-V^{(j)}_a\bar{\chi}^{(j)}_a,
\label{eq:gap_intraorb}
\end{equation}
where
\begin{equation}
\bar{\chi}^{(j)}_a
=
\frac{1}{N_{\mathbf{k}}}
\sum_{\mathbf{k}}
\chi^{(j)}_{aa}(\mathbf{k})
\label{eq:chi_shell}
\end{equation}
is the BZ-averaged anomalous density, with the Debye energy cutoff included in its evaluation.

Within the momentum-independent, intraorbital pairing approximation, the spin-triplet pairing potential necessarily vanishes due to fermionic antisymmetry, which requires
$\Delta_{aa}^{(t)}(\mathbf{k})=-\Delta_{aa}^{(t)}(-\mathbf{k})$.
However, this does not preclude the emergence of triplet anomalous correlations through the SPE. In particular, spin-orbit coupling and interfacial hybridization can induce finite triplet components of the anomalous density, even when the pairing interaction generates only a spin-singlet pairing potential. These induced correlations must satisfy fermionic antisymmetry, exhibiting odd spatial parity or odd-frequency dependence, and can therefore coexist with a purely singlet local pairing potential~\cite{linder_rmp2019}.

The momentum-independent approximation corresponds to a local pairing interaction in the Wannier representation, which, when restricted to intraorbital, even-frequency pairing, yields a spin-singlet pairing potential. Importantly, a momentum-independent pairing potential in the Wannier basis (i.e., in the Wannier gauge) does not necessarily imply an isotropic superconducting gap in the band representation (Hamiltonian gauge). Indeed, the momentum-dependent orbital composition of Bloch states can generate distinct superconducting gaps on different Fermi-surface sheets, as well as gap anisotropy within individual bands, whenever the orbital-resolved pairing potential differs. This follows from the transformation of the pairing matrix into the band representation, $\Delta^{(\mathrm{H})}(\mathbf{k})=U^\dagger(\mathbf{k})\Delta^{(\mathrm{W})}U^*(-\mathbf{k})$, where $U(\mathbf{k})$ diagonalizes the normal-state Hamiltonian. The approximation is therefore compatible with multiband, anisotropic superconductivity even without explicitly accounting for the momentum and frequency dependence of the microscopic pairing interaction. For conventional phonon-mediated SCs, this approximation provides an efficient effective description that retains material-specific electronic structure and orbital hybridization, although it cannot capture all the anisotropy associated with the underlying electron-phonon coupling.

If the orbital dependence of the pairing interaction is further neglected and a common pairing potential is assumed for the retained orbitals, the
self-consistency equation can be written as
\begin{equation}
\Delta^{(j)}
=
-V^{(j)}\bar{\chi}^{(j)},
\label{eq:uniform_gap}
\end{equation}
where $\bar{\chi}^{(j)}$ is the anomalous density averaged over the retained orbitals. 

It is important to distinguish the effective pairing interaction $V$  from the superconducting pairing potential $\Delta$. While $V$ primarily reflects the intrinsic properties of a material and the strength of its microscopic pairing mechanism, such as electron-phonon coupling, $\Delta$ is determined self-consistently by the interplay between this interaction and the anomalous electronic density. Consequently, $\Delta$ depends not only on the pairing interaction but also on the electronic structure, temperature, and geometry of the system, including interfacial hybridization and proximity effects. This distinction is particularly relevant in heterostructures, where the local pairing potential can be strongly modified by the surrounding materials, even when the underlying pairing interaction remains approximately unchanged.

In the following, we develop the theoretical and computational framework step by step, illustrating each methodological advance through its application to \ce{Nb}/\ce{Bi2Te3} heterostructures. We conclude with a systematic comparison of our predictions with experimental findings for this material platform.

\section{Coarse-grained pairing from first-principles Migdal-Eliashberg calculations}

The first step of our procedure is to calibrate the effective pairing interaction $V$ introduced in the previous section.
Rather than treating $V$ as an independent phenomenological parameter, we determine it by requiring the Wannier--BdG self-consistency equations to reproduce a reference superconducting pairing potential obtained from experiment or microscopic calculations. The resulting interaction provides a static, coarse-grained description of the microscopic pairing mechanism, which can be transferred to the heterostructure without explicitly treating the microscopic pairing mechanism in the entire system.

Starting from a reference pairing potential $\Delta_{\mathrm{in}}$ at temperature $T_0$, we construct the BdG Hamiltonian in Eq.~\eqref{eq:bdg} using the normal-state Wannier Hamiltonian and diagonalize it to obtain the quasiparticle energies and eigenvectors. We then evaluate the anomalous density using Eq.~\eqref{eq:chi_k}, restricting the quasiparticle contributions to the Debye energy window  as described in the previous section. We project the resulting anomalous density
onto the singlet and triplet channels and perform the BZ average of the relevant intraorbital components. Finally, we extract the pairing interaction $V$ by inverting Eq.~\eqref{eq:gap_intraorb} or, within the orbital-averaged approximation, Eq.~\eqref{eq:uniform_gap}. 

Once the pairing interaction $V$ is determined, we assume it to be temperature independent and solve the BdG equations self-consistently at any temperature \(T\). At each iteration, we calculate the anomalous density from the BdG eigenvectors and update the pairing potential through the self-consistency equation. The complete workflow is summarized in Fig.~\ref{fig:workflow_tc}(a).

The orbital-dependent formulation also accommodates multiple
superconducting pairing potentials. By assigning distinct initial pairing potentials to different Wannier orbitals, we can extract the corresponding pairing interactions separately using Eq.~\eqref{eq:gap_intraorb}. In contrast, the orbital averaged approximation provides a more efficient description when a single effective interaction is sufficient, as in the case of many elemental SCs~\cite{Mori2024}.

We first validate our approach against anisotropic ME calculations for elemental \ce{Nb}, performed using the EPW code~\cite{lee2023electron,Mori2024}.
The temperature-dependent ME pairing potential $\Delta_{n\mathbf{k}}$ is fitted using the BCS prediction for the superconducting gap~\cite{gross1986anomalous},
\begin{equation}
    \Delta(T) = \Delta_0 \tanh\!\left(1.74\sqrt{T_c/T - 1}\right),
\end{equation}
to extract the zero-temperature pairing potential $\Delta_0$, which serves as the reference input for the Wannier--BdG calculation ($\Delta_{in} = \Delta_0$). Alternatively, the input pairing potential can be obtained from an average of the band- and momentum-dependent pairing potential $\Delta_{n\mathbf{k}}$. In principle, our method requires the input pairing potential at only one reference temperature; the ME calculations at additional temperatures are performed here to validate the temperature dependence predicted by the Wannier--BdG framework.

Figure~\ref{fig:workflow_tc}(b) compares the temperature dependence of the superconducting pairing potential obtained from ME and self-consistent Wannier--BdG calculations. The two approaches show excellent agreement, with $T_c=14.77$~K from ME theory and $T_c=14.75$~K from Wannier--BdG, as obtained from the BCS fits.

\newlength{\rowh}\setlength{\rowh}{7.5cm} 

\begin{figure}[h]
  \centering
  \subfloat[]{%
    \label{fig:flowchart}%
    \resizebox{!}{\rowh}{%
    \begin{tikzpicture}[
      font=\small,
      box/.style={
        draw=teal!70!black, line width=1pt, rounded corners=6pt,
        text width=4.0cm, minimum height=1.6cm, inner sep=3mm,
        align=center},
      wide/.style={box, text width=10.0cm, fill=teal!22},
      decision/.style={
        draw=teal!70!black, line width=1pt, diamond, aspect=2.2,
        text width=2.8cm, inner sep=1mm, align=center},
      arrow/.style={-{Latex[length=2.6mm]}, line width=1pt,
                    draw=teal!70!black},
    ]

    \def\xL{0}   \def\xR{6.0}   \def\xC{3.0}

    \node[wide]     at (\xC,  0.00) (input) {\textbf{Input data:}\\
      Wannier Hamiltonian, Wannier centers,
      and initial pairing potential \(\Delta_{\mathrm{in}}\) at temperature \(T_0\)};

    \node[box]      at (\xL, -2.35) (solve1) {Solve Eq.~\eqref{eq:bdg} at \(T_0\) and
      compute \(\bar{\chi}_{a}^{(j)}\) or \ \(\bar{\chi}^{(j)}\)};

    \node[box]      at (\xR, -2.35) (extract) {Extract
      \(V_a^{(j)}\) from Eq.~\eqref{eq:gap_intraorb} or \(V^{(j)}\) from
      Eq.~\eqref{eq:uniform_gap}};

    \node[box]      at (\xR, -4.70) (solve2) {Solve Eq.~\eqref{eq:bdg} at \(T\) and recompute \(\bar{\chi}_{a}^{(j)}\) or \(\bar{\chi}^{(j)}\)};

    \node[box]      at (\xL, -4.70) (newdelta) {With \(V\) fixed, compute \(\Delta_{\mathrm{new}}\) from Eq.~\eqref{eq:gap_intraorb} or
      Eq.~\eqref{eq:uniform_gap}};

    \node[decision] at (\xL, -7.30) (conv) {Converged?\\[0.5mm]
      \mbox{\(|\Delta_{\mathrm{new}}-\Delta|<\delta\)}};

    \node[box]      at (\xR, -7.30) (update) {Update the pairing potential\\[0.6mm]
     \mbox{\(\Delta \leftarrow \alpha\Delta_{\mathrm{new}}
            +(1-\alpha)\Delta\)}};

    \node[wide]     at (\xC, -9.85) (output) {\textbf{Output:}\\
      \(\Delta(T)\), \(\chi(T)\), and local density of states};

    \draw[arrow] (input.south -| solve1.north) -- (solve1.north);
    \draw[arrow] (solve1.east)    -- (extract.west);
    \draw[arrow] (extract.south)  -- (solve2.north);
    \draw[arrow] (solve2.west)    -- (newdelta.east);
    \draw[arrow] (newdelta.south) -- (conv.north);
    \draw[arrow] (conv.east) -- node[above,font=\footnotesize] {No}
                 (update.west);
    \draw[arrow] (update.north)   -- (solve2.south);
    \draw[arrow] (conv.south) -- node[right,font=\footnotesize] {Yes}
                 (conv.south |- output.north);

    \end{tikzpicture}}}%
  \hspace{0mm}%
  \subfloat[]{%
    \label{fig:nb_tc}%
      \includegraphics[width= 0.85\linewidth]{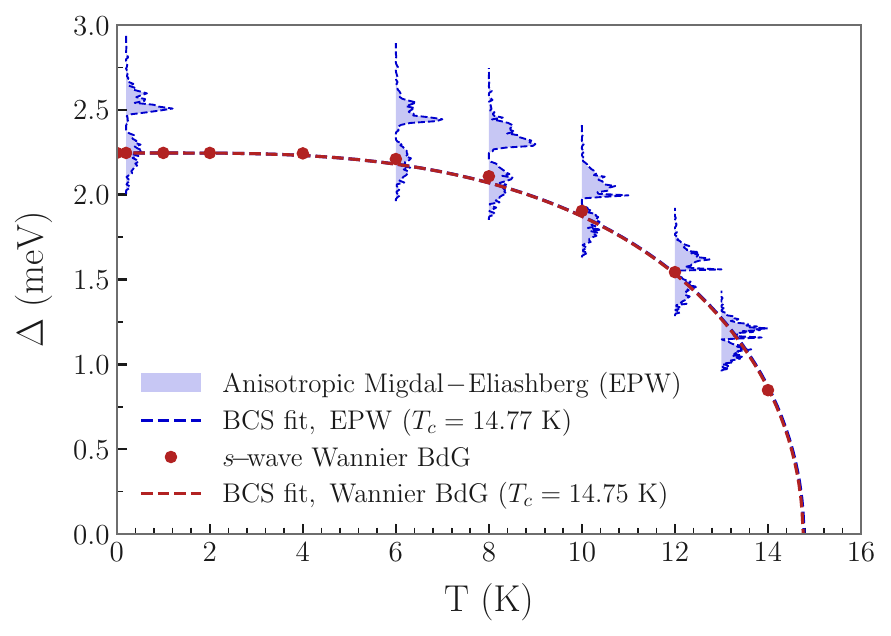}}
  \caption{%
    (a) Workflow for extracting the effective interaction parameters and
    performing the self-consistent BdG calculations.
    (b) Superconducting pairing potential of \ce{Nb} versus temperature from the Wannier--BdG $s$-wave approximation and from Migdal-Eliashberg theory (EPW), with BCS fits. Shading spans the anisotropic pairing potential distribution at each temperature.}
  \label{fig:workflow_tc}
\end{figure}

\begin{figure*}
    \centering
    \includegraphics[width=0.95\textwidth]{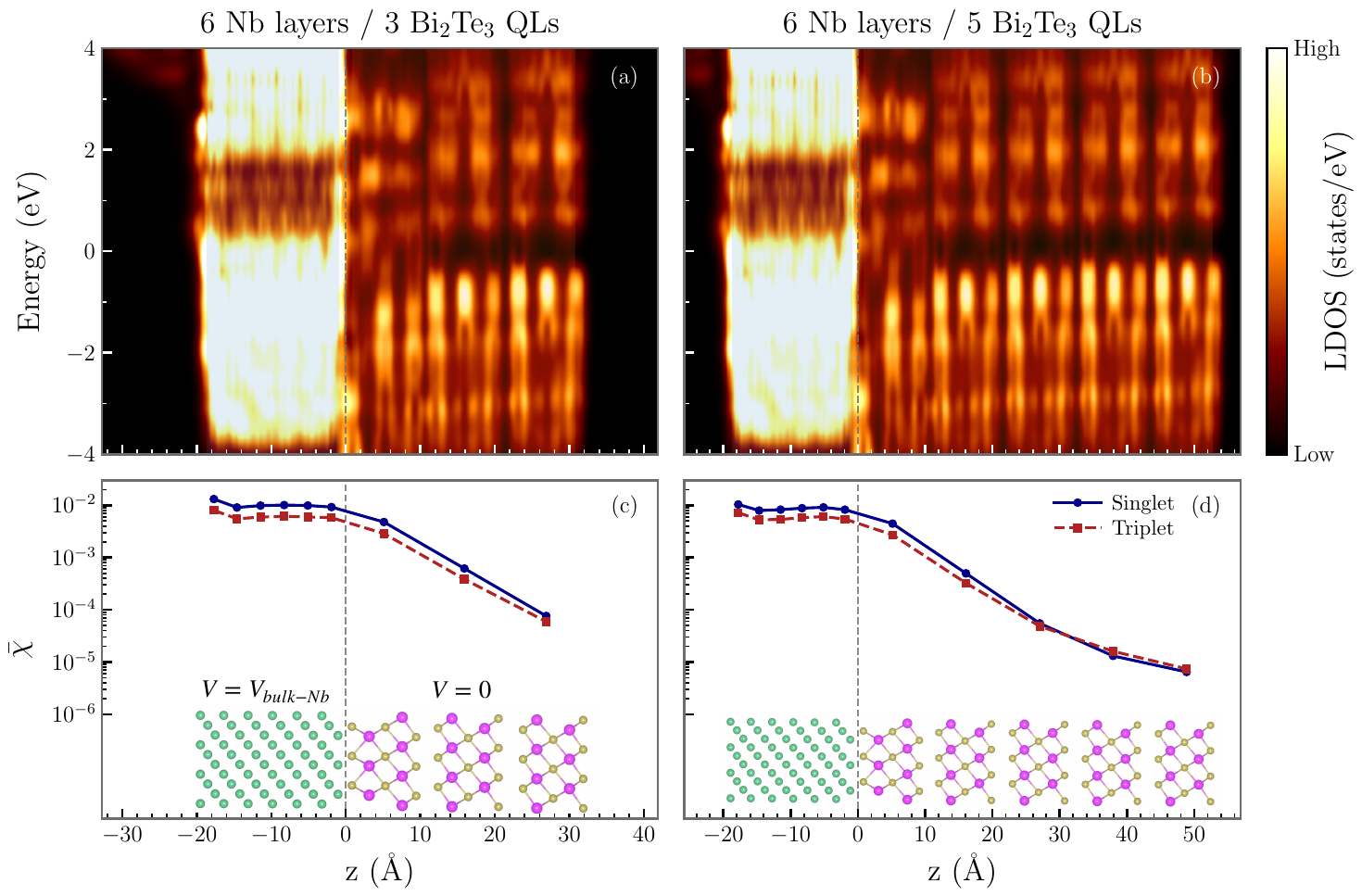}
    \caption{Layer-resolved electronic structure and superconducting pairing correlations of the \ce{Nb}/\ce{Bi2Te3} heterostructures with 3QL (left) and 5QL (right). (a,b) Normal-state layer-resolved local density of states (LDOS), showing the band bending and interfacial metallization of \ce{Bi2Te3}. (c,d) Spatial profiles of the momentum-averaged magnitudes of the singlet (blue solid lines) and triplet (red dashed lines) anomalous densities along the out-of-plane direction $z$. The magnitudes of the layer-projected anomalous densities are evaluated at each $k$-point before performing the BZ summation. The pairing interaction is nonzero only in the \ce{Nb} region, $V_{\ce{Nb}}=V_{\ce{Nb}}^{\mathrm{bulk}}$, and is set to zero in \ce{Bi2Te3}.}
    \label{fig:ldos-chi}
\end{figure*}
\section{Superconducting proximity in N\lowercase{b}/B\lowercase{i}$_2$T\lowercase{e}$_3$ heterostructures}

Having validated the extraction of the effective pairing interaction $V$ for bulk \ce{Nb}, we now
apply the self-consistent Wannier--BdG approach to \ce{Nb}/\ce{Bi2Te3} heterostructures, which provide a model system for investigating the interplay between SPE, spin-orbit coupling, and topological surface states. Recent scanning tunneling spectroscopy studies have investigated the induced superconducting gap and its dependence on the thickness of the \ce{Bi2Te3} film, providing an experimental basis for assessing our theoretical results~\cite{Zang_nanolett_2021,Hlevyack_nanolett_2025}.

\subsection{Interfacial electronic structure: charge transfer and band bending}

We consider heterostructures consisting of six \ce{Nb(111)} layers, each comprising three atomic planes, coupled to \ce{Bi2Te3} films with 3 and 5 quintuple layers (QLs). The chosen film thicknesses match those of experimental samples~\cite{Zang_nanolett_2021,Hlevyack_nanolett_2025}, allowing us to probe the thickness dependence of the induced superconducting properties. The approximately 6\% lattice mismatch is accommodated by straining the \ce{Nb} slab in-plane while keeping \ce{Bi2Te3} at its experimental lattice parameters $a=4.38$~\AA~\cite{ATUCHIN20121119}.

Before investigating the SPE, we first examine the normal-state electronic structure. When two materials with different work functions are brought into contact, charge transfer occurs until their Fermi levels align, leading to band bending near the interface. Previous computational studies have shown that charge transfer, band bending, and interfacial hybridization can modify the electronic states near the Fermi level and influence the SPE ~\cite{stolyarov2021superconducting, russmann_arxiv2022,reho_prb2026}. In particular, band bending can bring conventional electronic states at the Fermi level, which may contribute to proximity-induced superconductivity alongside the topological surface states.

As a first step to assess band alignment, we calculate the work functions of the isolated \ce{Nb(111)} and \ce{Bi2Te3} slabs, as described in Sec.~\ref{sec:methods}.  We obtain 3.39~eV for \ce{Nb(111)} and 4.80~eV for both the 3QL and 5QL \ce{Bi2Te3} slabs. The lower work function of \ce{Nb} favors electron transfer from \ce{Nb} to \ce{Bi2Te3}, consistent with the downward band bending that we observe on the \ce{Bi2Te3} side near the interface in our DFT calculations. This is shown in the layer-resolved local density of states (LDOS) reported in Fig.~\ref{fig:ldos-chi} (a) and (b) for the 3QL and 5QL heterostructures respectively.

As shown in the LDOS, the \ce{Nb} layers exhibit a uniform metallic spectrum, while the local electronic structure of \ce{Bi2Te3}  changes significantly with the distance of the layer from the interface. The QLs closest to the interface become metallic due to interfacial hybridization and charge redistribution, as the bottom of the conduction band is bent down below the Fermi level. Moving away from the interface, the insulating gap at Fermi becomes visible from the third QL onward. In Fig.~S1 of the Supplementary Material (SM)~\cite{SM}, we show the layer-resolved spectral density, which reveals the emergence of Dirac-like topological surface states in the outermost QLs. Only the 5QL system seems to display a band gap in the internal region, while all layers in the 3QL interface exhibit a finite spectral density around the Fermi level.
\begin{figure*}
    \centering
    \includegraphics[width = 0.85\textwidth]{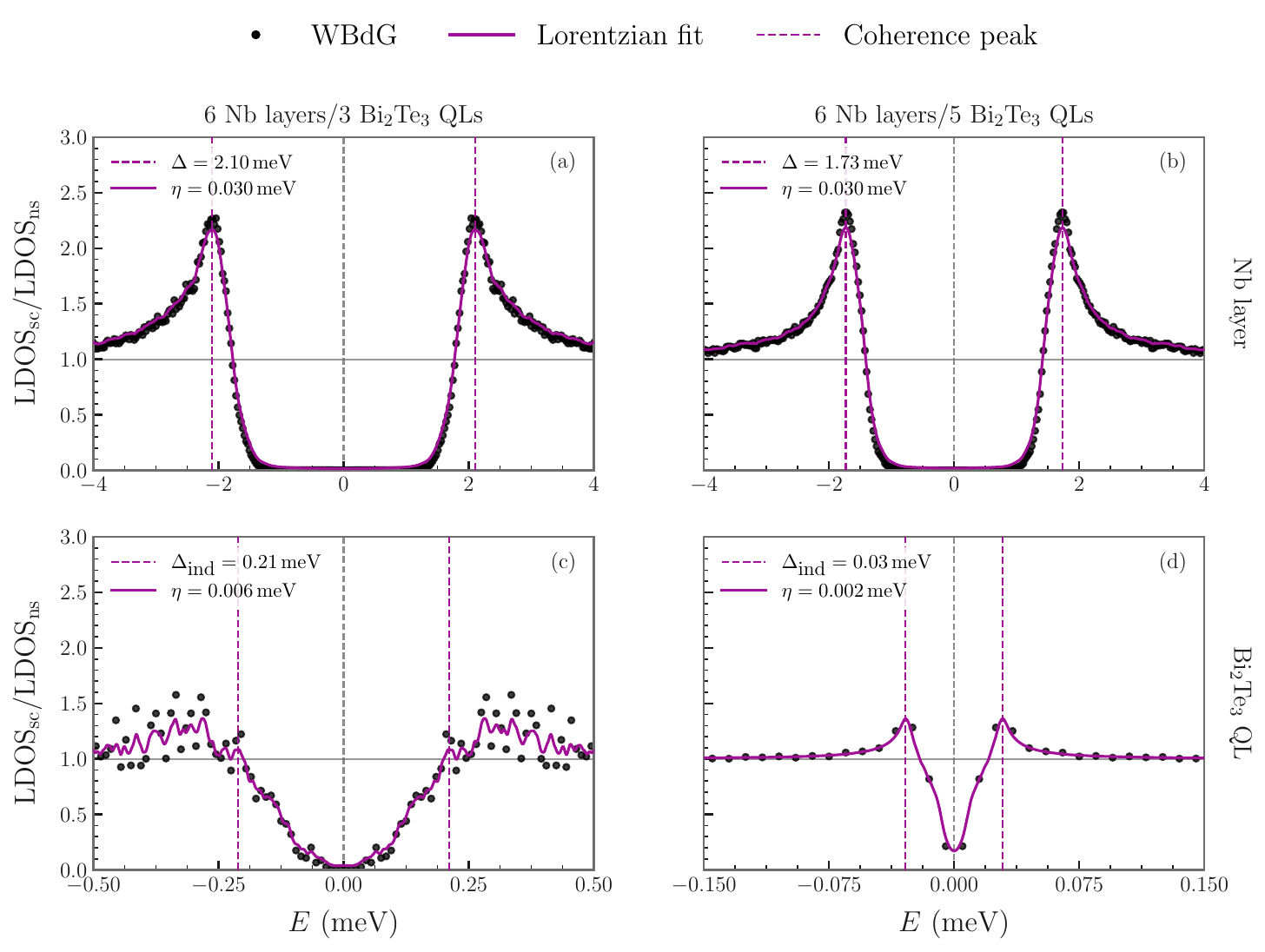}
    \caption{Superconducting local density of states (LDOS$_{\mathrm{sc}})$ normalized with respect to the normal-state LDOS ($\mathrm{LDOS}_{\mathrm{ns}}$), calculated using the self-consistent Wannier--BdG approach for the \ce{Nb}/\ce{Bi2Te3} heterostructures with 3QL (left) and 5QL (right). (a,b) LDOS of the middle \ce{Nb} layer. (c,d) LDOS of the outermost \ce{Bi2Te3} QL. Black dots show the calculated LDOS, magenta lines show the corresponding data fitted with a Lorentzian curve, and dashed magenta vertical lines indicate the coherence-peak positions at $\pm\Delta$. The broadening parameter $\eta$ is indicated in each panel.}
    \label{fig:ldos_bdg}
\end{figure*}
\subsection{Self-consistent superconductivity and induced pairing correlations}

Now we investigate the SPE in the heterostructure by solving self-consistently the Wannier--BdG equations with an on-site pairing that depends on the centre of the localized WF considered (Eq.~\eqref{eq:gap_intraorb}). Details of the construction of the WFs are provided in Sec.~\ref{sec:methods}, while a comparison between the DFT and Wannier-interpolated band structures is presented in Fig.~S2 of the SM. We set the pairing interaction to zero in the \ce{Bi2Te3} region, $V_{\ce{Bi2Te3}}=0$, while in the \ce{Nb} layers we use the pairing interaction extracted from bulk \ce{Nb}(111), $V_{\ce{Nb}}=V_{\mathrm{Nb}}^{\mathrm{bulk}}$. This choice is motivated by the absence of intrinsic superconductivity
in \ce{Bi2Te3}, consistent with the much weaker electron--phonon
coupling reported for the \ce{Bi2Te3} family
($\lambda\sim0.05$)~\cite{heid2017electron}, compared with
\ce{Nb} ($\lambda\sim1.15$--$1.23$)
~\cite{Ponosov2012,daams1980thermodynamic}.

Starting from the bulk \ce{Nb} pairing potential, we perform self-consistent Wannier--BdG calculations at $T\approx0$ and evaluate the layer-resolved singlet and triplet anomalous densities $\chi$. Although the pairing potential $\Delta$ and the microscopic interaction $V$ are zero in \ce{Bi2Te3}, finite superconducting correlations are induced through its coupling to \ce{Nb}.

Figures~\ref{fig:ldos-chi}(c) and (d) show the layer-resolved magnitudes of the singlet and triplet anomalous densities for the 3QL and 5QL heterostructures, respectively. For each layer $L$, we define
\begin{align}
    \overline{\chi}_{\mathrm{s},L}
    &=
    \sum_{\mathbf{k}} w_{\mathbf{k}}
    \left|\mathrm{Tr}_{L}\,
    \chi^{(0)}(\mathbf{k})\right|,
    \label{eq:chi_s_layer}\\
    \overline{\chi}_{\mathrm{t},L}
    &=
    \sum_{\mathbf{k}} w_{\mathbf{k}}
    \left\|\mathrm{Tr}_{L}\,
    \boldsymbol{\chi}_{\mathrm{t}}(\mathbf{k})\right\|,
    \label{eq:chi_t_layer}
\end{align}
where $\chi^{(0)}(\mathbf{k})$ is the spin-singlet component of the anomalous density and
$\boldsymbol{\chi}_{\mathrm{t}}(\mathbf{k})=
(\chi^{(1)}(\mathbf{k}),\chi^{(2)}(\mathbf{k}),
\chi^{(3)}(\mathbf{k}))$ collects its three
spin-triplet components.
$\mathrm{Tr}_{L}$ denotes the trace over the WFs centered on layer $L$, and $w_{\mathbf{k}}$ is the weight associated with each $k$-point in the BZ, chosen according to the prescription described in Sec.~\ref{sec:montecarlosampling}. For the singlet component, we take the complex modulus, while for the triplet component we take the Euclidean norm of the three orbital-traced components. In both cases, we evaluate the magnitude at each $k$-point before performing the BZ summation to avoid cancellations between contributions at different momenta. These quantities therefore measure the magnitude of the pairing correlations in each channel rather than their net momentum-averaged amplitude.

Both singlet and triplet amplitudes remain relatively large across the \ce{Nb} layers, with the singlet component being larger. The amplitudes in the first \ce{Bi2Te3} QL are similar for the two heterostructures. Both components decay rapidly into the \ce{Bi2Te3} film with increasing distance from the interface, exhibiting similar decay profiles. In the 5QL heterostructure, the triplet component becomes comparable to the singlet component in the inner and outer QLs. In the outermost QL, however, both components are strongly suppressed, with amplitudes approximately three orders of magnitude smaller than those in the \ce{Nb} region.

To characterize the induced superconducting correlations, we calculate the layer-resolved LDOS within the self-consistent Wannier--BdG approach and normalize it by the corresponding normal-state LDOS; this can be directly compared to scanning tunneling spectroscopy measurements. Figure~\ref{fig:ldos_bdg}(c) and (d) show the normalized LDOS of the outermost \ce{Bi2Te3} QL for the 3QL and 5QL heterostructures, respectively. The coherence peaks indicate an induced superconducting gap of approximately 0.21~meV in the 3QL system, which decreases to 0.03~meV in the 5QL system. This strong reduction with increasing \ce{Bi2Te3} thickness is consistent with the steep decay of the anomalous density discussed above.

The \ce{Nb} layers also show a reduction of the superconducting gap with increasing \ce{Bi2Te3} thickness. As shown in Fig.~\ref{fig:ldos_bdg}(a) and (b), the coherence-peak energy in the middle \ce{Nb} layer decreases from 2.1~meV in the 3QL system to 1.73~meV in the 5QL system. This behavior is consistent with an inverse proximity effect for a thin slab, in which coupling to the nonsuperconducting \ce{Bi2Te3} layers suppresses superconductivity in few layers of \ce{Nb}.
\begin{figure*}
    \centering
    \includegraphics[width = 1\textwidth]{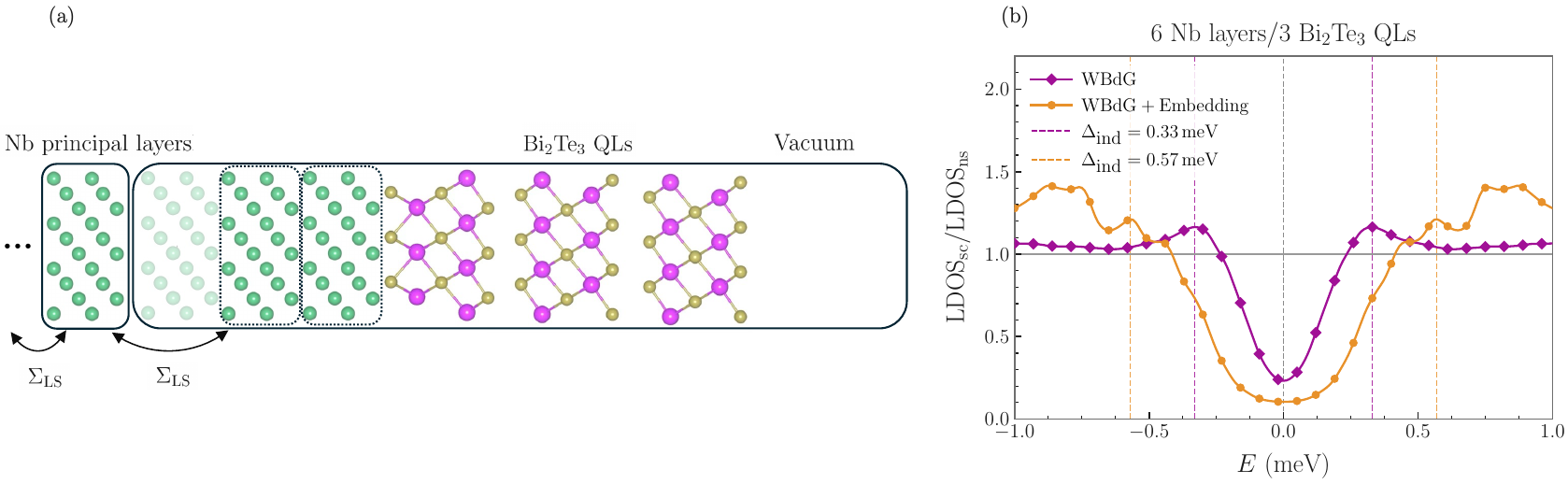}
    \caption{Real-space embedding of a semi-infinite superconducting \ce{Nb} substrate in \ce{Nb}/\ce{Bi2Te3} heterostructures. (a) Schematic of the embedded system, showing the \ce{Nb} principal layers coupled to the slab through the embedding potential $\Sigma_{\mathrm{LS}}$. \ce{Nb}, \ce{Bi}, and \ce{Te} atoms are represented by green, pink, and gold spheres, respectively. (b) Superconducting layer-resolved local density of states (LDOS$_{\mathrm{sc}}$) at the outermost \ce{Bi2Te3} QL of the 3QL heterostructure, calculated using Wannier--BdG with and without real-space embedding, normalized with respect to the normal-state LDOS (LDOS$_{\mathrm{ns}}$). Both calculations use the same spectral broadening, $\eta=0.04$~meV. Coupling to the semi-infinite superconducting substrate reduces the finite-size effects associated with the thin \ce{Nb} slab, resulting in a larger induced gap.} 
    \label{fig:embed-structure}
\end{figure*}
\subsection{Mesoscopic superconductivity through real-space embedding}

The finite thickness of the simulated \ce{Nb} slab
(approximately 2~nm) can affect both the direct and inverse SPE, whereas experimental heterostructures typically contain much thicker superconducting films, with thicknesses ranging from a few to several tens of nanometers~\cite{Zang_nanolett_2021,Hlevyack_nanolett_2025}. To reduce these finite-size effects without explicitly increasing the number of simulated \ce{Nb} layers, we employ the embedding approach introduced in Ref.~\cite{bau_prr_2026}. In this approach, the presence of a semi-infinite superconducting substrate renormalizes the Green's function of the simulated interface  through two local, frequency-dependent self-energies, referred to as the normal and anomalous
embedding potentials. 

As illustrated in Fig.~\ref{fig:embed-structure}(a), we construct the semi infinite \ce{Nb} lead from principal layers (PLs), each comprising two \ce{Nb}(111) layers, corresponding to six atomic planes along the [111] direction. The PL thickness is chosen such that only nearest-neighbor interlayer hoppings can be retained to a good approximation~\cite{Nardelli1999,Calzolari2004}. To avoid coupling the bulk lead to the electronic states modified by the free \ce{Nb} surface, we select a PL in the interior of the \ce{Nb} slab, where the electronic structure more closely resembles that of bulk \ce{Nb}. We match the WFs of this PL to their bulk counterparts and replace the portion of the slab extending from the matching region toward the free \ce{Nb} surface with the semi-infinite lead. Since the bulk and slab WFs are obtained from independent calculations,
differences in their gauge choices can introduce spurious artifacts when coupling the corresponding Hamiltonians.
To minimize these discrepancies, we apply the Hamiltonian correction procedure introduced in Ref.~\cite{Lihm2019}

Following the strong-coupling formulation of Ref.~\cite{bau_prr_2026}, we partition the system into the explicitly simulated interface region $A$, containing the retained \ce{Nb} atomic planes and the \ce{Bi2Te3} film, and the semi-infinite \ce{Nb} substrate $B$. By projecting the Green's function of the full system onto region $A$, we integrate out the degrees of freedom of the substrate, giving rise to a frequency-dependent embedding self-energy $\Sigma_{\mathrm{LS}}(\omega)$~\cite{chiarotti2024energies,Ferretti2024}, as illustrated in Fig.~\ref{fig:embed-structure}(a). To describe the resulting renormalization of the interface Green's function in terms of normal and anomalous embedding potentials, we calculate the corresponding surface Green's functions of the isolated semi-infinite substrate, $G_0^{(B)}(\omega)$ and $F_0^{(B)}(\omega)$, using the iterative López-Sancho scheme \cite{lopezsancho_jpf1984,lopezsancho_jpf1985}. This scheme recursively incorporates the contributions of successive PLs, yielding the semi-infinite limit without explicitly constructing the entire substrate.

We first define the effective normal Green's function of the isolated interface region as
\begin{equation}
G_{\mathrm{e}}^{(A)}(\omega)
=
G_0^{(A)}(\omega)
+
F_0^{(A)}(\omega)
\left[G_0^{(A)T}(-\omega)\right]^{-1}
F_0^{(A)\dagger}(\omega),
\label{eq:effective_normal_gf}
\end{equation}
where $G_0^{(A)}$ and $F_0^{(A)}$ are the normal and anomalous Green's functions of the isolated interface region. The normal embedding potential is constructed as
\begin{equation}
\nu_{\mathrm{no}}^{(B)}(\omega)
=
\gamma^{(AB)}G_0^{(B)}(\omega)
\gamma^{(AB)\dagger},
\label{eq:normal_embedding}
\end{equation}
where $\gamma^{(AB)}$ is the single-particle hopping matrix connecting regions $A$ and $B$, obtained from the Wannier Hamiltonian. The normal embedding potential renormalizes the effective normal Green's function, yielding
\begin{equation}
G_{\mathrm{ne}}^{(A)}(\omega)
=
\left[
\left[G_{\mathrm{e}}^{(A)}(\omega)\right]^{-1}
-
\nu_{\mathrm{no}}^{(B)}(\omega)
\right]^{-1}.
\label{eq:normally_embedded_gf}
\end{equation}

The anomalous embedding potential is then constructed as
\begin{equation}
\begin{aligned}
\nu_{\mathrm{an}}^{(B)}(\omega)
&=
\left[G_{\mathrm{e}}^{(A)}(\omega)\right]^{-1}
F_0^{(A)}(\omega)
\left[G_0^{(A)T}(-\omega)\right]^{-1}
\\
&\quad+
\gamma^{(AB)}F_0^{(B)}(\omega)
\gamma^{(AB)T}.
\end{aligned}
\label{eq:anomalous_embedding}
\end{equation}
The anomalous embedding potential contains two contributions: a self-embedding term accounting for the intrinsic superconductivity of region $A$ and a term arising from coupling to the superconducting substrate. The anomalous renormalization of $G_{\mathrm{ne}}^{(A)}$ yields the fully renormalized normal Green's function
\begin{equation}
\begin{aligned}
G^{(A)}(\omega)
&=
G_{\mathrm{ne}}^{(A)}(\omega)
-
G_{\mathrm{ne}}^{(A)}(\omega)
\nu_{\mathrm{an}}^{(B)}(\omega)
\\
&\quad\times
G_{\mathrm{ne}}^{(A)T}(-\omega)
\nu_{\mathrm{an}}^{(B)\dagger}(\omega)
G^{(A)}(\omega).
\end{aligned}
\label{eq:fully_embedded_normal_gf}
\end{equation}
The corresponding anomalous Green's function is obtained from
\begin{equation}
\begin{aligned}
F^{(A)\dagger}(\omega)
&=
G_{\mathrm{ne}}^{(A)T}(-\omega)
\nu_{\mathrm{an}}^{(B)\dagger}(\omega)
G^{(A)}(\omega).
\end{aligned}
\label{eq:fully_embedded_anomalous_gf}
\end{equation}
The fully renormalized normal and anomalous Green's functions are used to calculate the superconducting LDOS and to determine the pairing potential self-consistently, respectively. For the complete derivation of the embedding equations, we refer to Appendix~C of Ref.~\cite{bau_prr_2026}.

To account for the spatial variation of the pairing potential near the interface, we determine it self-consistently in an enlarged region containing two additional \ce{Nb} PLs. As in the finite-slab calculations,
we extract the effective pairing interaction from bulk
\ce{Nb}(111), using maximally localized Wannier functions (MLWFs) in this case. At each temperature, we obtain the bulk \ce{Nb} pairing potential from the Wannier--BdG calculations and use it both as the fixed pairing potential in the semi-infinite substrate (region $B$) and as the initial guess in the \ce{Nb} portion of the enlarged region. At each iteration, we obtain the anomalous density from the anomalous Green's function and update the pairing potential using the self-consistency equation. This procedure is repeated until convergence of the pairing potential is reached. We then restrict the converged pairing potential to region $A$ and evaluate the superconducting LDOS at the outermost \ce{Bi2Te3} QL from the resulting embedded BdG Green's function.

Figure~\ref{fig:embed-structure}(b) compares the normalized LDOS at the outermost \ce{Bi2Te3} QL of the 3QL heterostructure, calculated with and without real-space embedding. Using the same spectral broadening of $\eta=0.04$~meV, the coherence-peak energy increases from 0.33~meV in the finite-slab Wannier--BdG calculation to 0.57~meV when the presence of a semi-infinite \ce{Nb} substrate is included through embedding potentials. This corresponds to an increase of approximately 73\%, highlighting the importance of accounting for the typically large thickness of the superconducting substrate when describing the proximity effect at the atomistic level.

To assess the role of finite-size effects associated with the superconducting substrate, we perform additional calculations for isolated \ce{Nb}(111) slabs of different thicknesses, both with and without embedding. As demonstrated in Appendix~\ref{app:finite-size}, coupling to a semi-infinite substrate substantially reduces the thickness dependence of the self-consistent pairing potential. This supports the use of real-space embedding to describe proximity-induced superconductivity in heterostructures with thick superconducting substrates.

\subsubsection{Doping effect}
\begin{figure*}
    \centering
    \includegraphics[width = 1\textwidth]{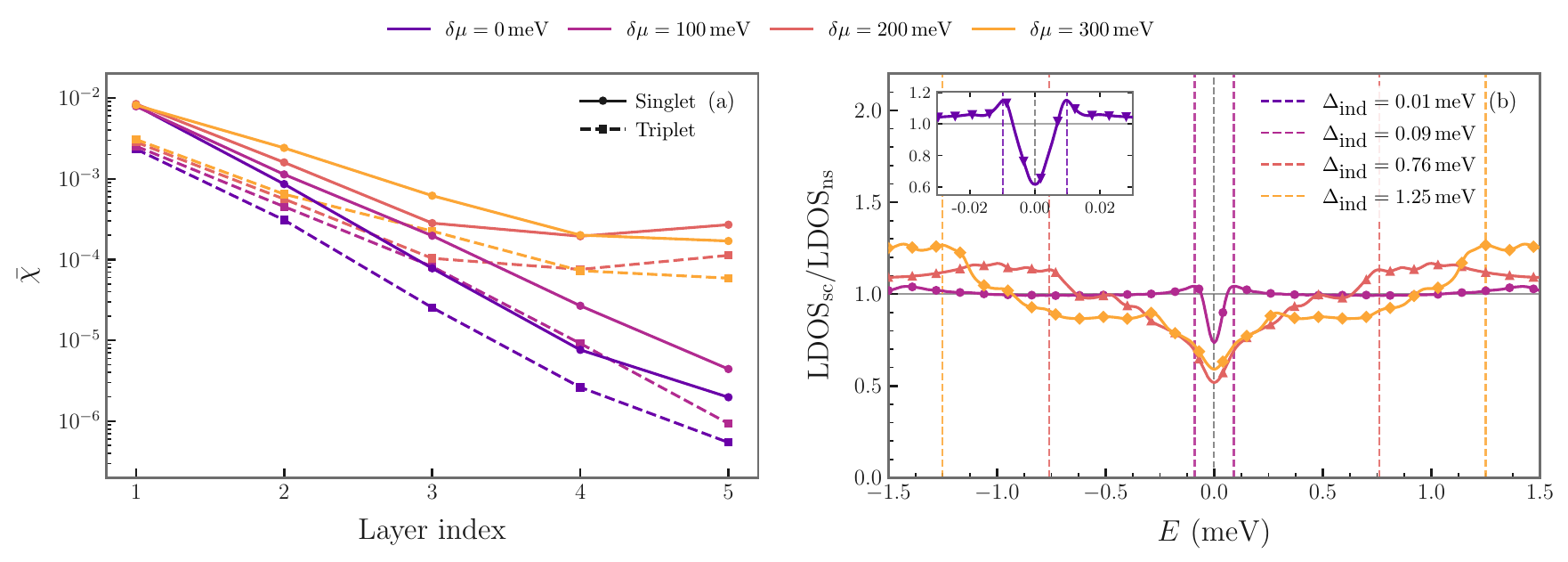}
    \caption{Effect of electron doping on the superconducting proximity effect in the \ce{Nb}/\ce{Bi2Te3} 5QL heterostructure. (a) Layer-resolved singlet (solid lines) and triplet (dashed lines) anomalous densities for different chemical-potential shifts applied to \ce{Bi2Te3}. (b) Superconducting layer-resolved local density of states (LDOS$_{\mathrm{sc}}$) at the outermost \ce{Bi2Te3} QL for the same doping levels, normalized with respect to the normal-state LDOS (LDOS$_{\mathrm{ns}}$). Dashed vertical lines indicate the corresponding coherence-peak energies. The inset enlarges the low-energy spectrum of the undoped system.
}
    \label{fig:chi-ldos-dop}
\end{figure*}
\begin{figure}
    \centering
    \includegraphics[width=\columnwidth]{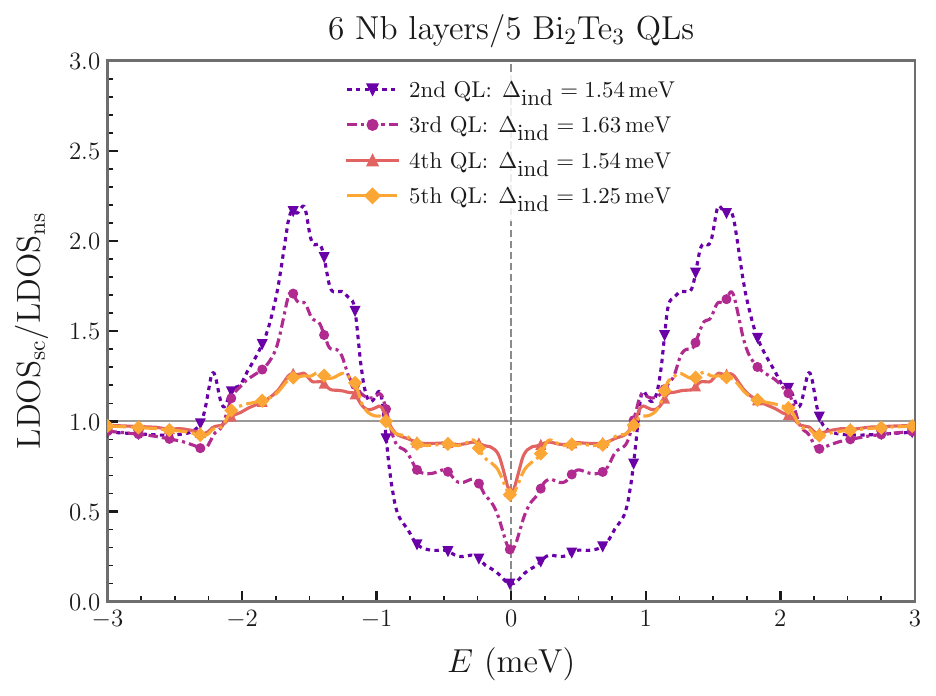}
    \caption{Superconducting layer-resolved local density of states (LDOS$_\mathrm{sc}$) for the second to fifth \ce{Bi2Te3} QLs of the embedded 5QL \ce{Nb}/\ce{Bi2Te3} heterostructure at $\delta\mu=300$~meV, normalized with respect to the normal-state LDOS ($\mathrm{LDOS}_{\mathrm{ns}}$). The induced superconducting gap $\Delta_{\mathrm{ind}}$ for each QL, extracted from the outer coherence peak, is indicated in the legend.}
    \label{fig:ldos-300}
\end{figure}
The position of the Fermi level can strongly influence the SPE, particularly in TIs such as \ce{Bi2Te3}. Previous SCDFT calculations have suggested that superconducting correlations penetrate deeper into \ce{Bi2Te3} when the Fermi level lies within the conduction band ~\cite{russmann_arxiv2022} due to the introduction of extended bulk states that can mediate superconducting correlations over longer distances. By contrast, when the Fermi level lies within the bulk gap, the SPE is primarily mediated by topological surface states, whose exponential localization limits the penetration of superconducting correlations. To investigate this effect, we model electron doping within the rigid-band approximation by uniformly shifting the on-site energies of the WFs localized in \ce{Bi2Te3}, while leaving the remaining Hamiltonian unchanged.

To characterize the spatial penetration of superconducting correlations in the embedded heterostructure, we calculate the anomalous density from the embedded anomalous Green's function as
\begin{equation}
    \chi^{(A)}(\mathbf{k})
    =
    -\frac{1}{\beta}
    \sum_{|\omega_n|<\omega_{\mathrm{D}}}
    F^{(A)}(\mathbf{k},i\omega_n),
    \label{eq:embedded_chi}
\end{equation}
where $\beta=(k_{\mathrm{B}}T)^{-1}$ and the sum runs over the fermionic Matsubara frequencies. We impose a hard cutoff on the Matsubara summation at the Debye 
energy $\omega_{\mathrm{D}}$~\cite{bakurskiy2018}.
We then evaluate the layer-resolved magnitudes of the singlet and triplet anomalous densities using the same definitions as in the finite-slab Wannier--BdG calculations.

Figure~\ref{fig:chi-ldos-dop}(a) shows the resulting singlet and triplet amplitudes for the 5QL heterostructure at different doping levels. The singlet amplitude in the first QL remains nearly unchanged, with a relative standard deviation of only 2.4\% across the doping levels, whereas the triplet amplitude increases by approximately 32\% between $\delta\mu=0$ and $\delta\mu=300$~meV. Electron doping significantly enhances the penetration of both singlet and triplet correlations into the \ce{Bi2Te3} film, particularly for $\delta\mu=200$ and 300~meV. While the singlet component remains dominant throughout the film, both components at the outermost QL are enhanced by approximately two orders of magnitude at these doping levels compared with the undoped system. These results indicate that electron doping primarily affects the spatial penetration of superconducting correlations rather than their amplitude near the interface.

We further examine the normalized LDOS at the outermost \ce{Bi2Te3} QL, shown in Fig.~\ref{fig:chi-ldos-dop}(b). The applied on-site energy shift of 100, 200 and 300~meV move upward the Fermi level from 83~meV above the Dirac point in the undoped system to respectively 183, 283, and 383~meV, covering a range comparable to that observed in doped \ce{Bi2Te3} samples~\cite{chen2009}. Over this range, the number of bands crossing the Fermi level increases, providing additional electronic states that can participate in the proximity effect. The coherence-peak energy increases from 0.01~meV without additional doping to 0.09, 0.76, and 1.25~meV for shifts of 100, 200, and 300~meV, respectively. This behavior is consistent with the enhanced penetration of superconducting correlations (anomalous density) shown in Fig.~\ref{fig:chi-ldos-dop}(a).

Overall, these results demonstrate that electron doping plays a crucial role in enhancing the SPE in \ce{Bi2Te3}, substantially increasing both the penetration of superconducting correlations and the induced superconducting gap at the outer surface. In particular, the emergence
of extended bulk states at the Fermi level provides additional channels for superconducting proximity, highlighting carrier concentration as a key factor controlling the superconducting properties of SC/TI heterostructures.

In Fig.~\ref{fig:ldos-300}, we show the layer-resolved LDOS for the second through fifth \ce{Bi2Te3} QLs of the embedded 5QL \ce{Nb}/\ce{Bi2Te3} heterostructure at $\delta\mu=300$~meV. Two distinct soft superconducting gaps can be clearly identified, one on the meV scale and the other approximately one order of magnitude smaller. While the spectral weight of the coherence peaks associated with the larger gap decreases substantially with increasing distance from the interface, the relative prominence of the inner gap increases, appearing most pronounced in the third QL. These distinct spatial trends suggest that the two gaps originate from different microscopic mechanisms, which we elucidate below by comparing our results with experiments and investigating their dependence on the bulk superconducting gap. Here, we anticipate that the larger gap can be primarily associated with interfacial states, whereas the smaller gap seems to originate from proximity-induced superconductivity in the topological surface states localized at the outermost QL.

\subsubsection{Temperature effects}
A key advantage of our self-consistent first-principles Wannier--BdG approach is its ability to describe superconductivity in large heterostructures at finite temperature. This capability provides a direct connection with experiments, where temperature is a readily accessible control parameter for probing superconducting properties and phase transitions. Hence, we now investigate the temperature dependence of the proximity-induced superconductivity in the 5QL heterostructure under a chemical-potential shift of 300~meV, which corresponds to a robust induced gap at zero temperature. We perform both the slab and semi-infinite \ce{Nb} lead calculations at finite temperature, using the temperature-dependent bulk \ce{Nb} pairing potential for the lead.

\begin{figure*}
    \centering
    \includegraphics[width = 0.9\textwidth]{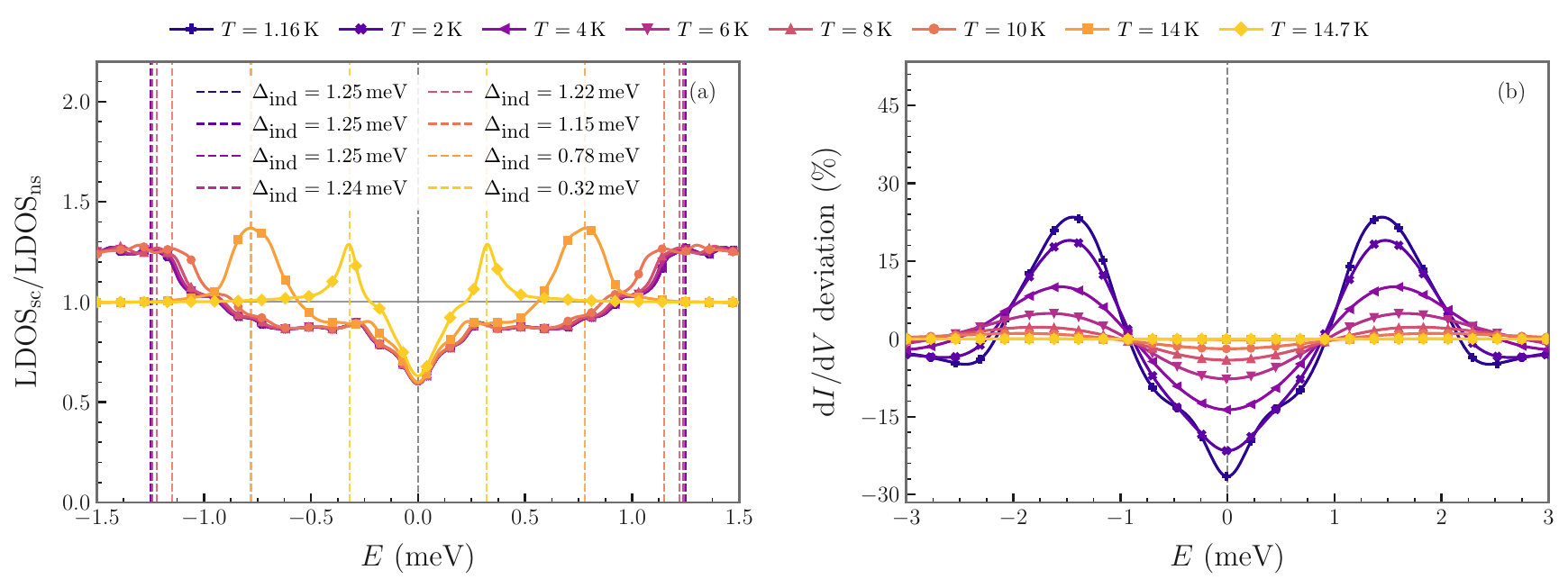}
    \caption{Temperature dependence of the superconducting proximity effect in the \ce{Nb}/\ce{Bi2Te3} 5QL heterostructure with a chemical-potential shift of 300~meV. (a) Layer-resolved local density of states (LDOS) at the outermost \ce{Bi2Te3} QL for different temperatures. Dashed vertical lines indicate the coherence-peak energies. The LDOS is normalized to the value obtained in absence of superconductivity ($\mathrm{LDOS}_{\mathrm{ns}}$). (b) Percentage deviation of the thermally broadened tunneling conductance from its normal-state value at the same temperatures. The decreasing spectral contrast with increasing temperature illustrates the difficulty of resolving proximity-induced superconducting features in tunneling measurements.}
    \label{fig:ldos-temp}
\end{figure*}

Figure~\ref{fig:ldos-temp}(a) shows the normalized LDOS at the outermost \ce{Bi2Te3} QL for different temperatures. As the temperature increases, the coherence peaks move toward the Fermi level, following the reduction of the \ce{Nb} superconducting gap. The coherence-peak energy decreases from 1.25~meV at 1.16~K to 0.32~meV at 14.7~K. Despite this reduction, the suppression of the LDOS at the Fermi level remains nearly unchanged, and the coherence peaks remain well defined even close to the critical temperature of \ce{Nb}.

To account for thermal broadening in tunneling measurements, we separately convolve the superconducting and normal-state LDOS with the negative derivative of the Fermi-Dirac distribution, $-\partial f/\partial E$, whose full width at half maximum is $3.53k_{\mathrm B}T$, and take the ratio of the resulting spectra. Assuming a constant tip DOS, this corresponds to the normalized differential conductance ($\mathrm{d}I/\mathrm{d}V$ deviation) measured in scanning tunneling spectroscopy. We neglect additional broadening due to lock-in modulation.

Figure~\ref{fig:ldos-temp}(b) shows that thermal broadening rapidly suppresses the superconducting features in the $\mathrm{d}I/\mathrm{d}V$ deviation, while the coherence-peak energy decreases much more gradually. The zero-bias deviation from the normal-state conductance decreases from 26.5\% at 1.16~K to 4.1\% at 8~K and 1.9\% at 10~K, although the \ce{Nb} lead gap still retains 85\% of its zero-temperature value at 10~K.
At 8~K, the energy resolution imposed by thermal broadening, $3.53k_{\mathrm B}T=2.43$~meV, is comparable to the separation between the coherence peaks, $2\Delta_{\mathrm{ind}}=2.44$~meV, making the individual peaks difficult to resolve in tunneling conductance spectra.

Our results show that thermal broadening can make the proximity-induced superconducting features experimentally undetectable well below the superconducting transition temperature of \ce{Nb}, even when the induced gap $\Delta_{\mathrm{ind}}$ remains finite. Therefore, the disappearance of these features in tunneling measurements alone cannot be taken as evidence for the closing of the induced gap.

\section{COMPARISON WITH EXPERIMENTS AND MICROSCOPIC INTERPRETATION}

Two scanning tunneling studies have investigated proximity-induced superconductivity in \ce{Bi2Te3}/\ce{Nb} heterostructures. Zang \textit{et al.}~\cite{Zang_nanolett_2021} grew \ce{Bi2Te3} on epitaxial \ce{Nb}(110) and observed coherence peaks at approximately 0.57~meV in 5QL films (the value is estimated from the coherence-peak positions in Fig. 2(c) of Ref.~\cite{Zang_nanolett_2021}), with the Fermi level located 150~meV above the Dirac point. In contrast, Hlevyack \textit{et al.}~\cite{Hlevyack_nanolett_2025} deposited polycrystalline \ce{Nb} onto \ce{Bi2Te3} and reported an induced gap of 0.123~meV from a Dynes fit to the 5QL film, with the conduction-band minimum near the Fermi level. The ratio of the induced superconducting gap to the corresponding \ce{Nb} gap, $\Delta_{\mathrm{ind}}/\Delta_{\mathrm{Nb}}$, is approximately 0.41 for Zang \textit{et al.} and 0.09 for Hlevyack \textit{et al.}
Beyond the different growth sequences and crystalline structures of \ce{Nb}, the two experiments differ in their interface preparation. Zang \textit{et al.} observed the formation of a Bi-deficient interfacial layer, whereas Hlevyack \textit{et al.} employed a flip-chip technique designed to suppress interfacial mixing. These differences in interface structure and chemical composition, together with differences in the electronic structure and carrier densities of the \ce{Bi2Te3} films, complicate a direct quantitative comparison between the two experiments.

Our calculations describe an ideal \ce{Nb}(111)/\ce{Bi2Te3} interface in the absence of structural disorder or chemical intermixing. Since the induced superconducting gap depends on the distance from the interface, we extract
$\Delta_{\mathrm{ind}}$ from the coherence-peak positions in the normalized LDOS of the outermost \ce{Bi2Te3} QL of the 5QL heterostructure [Fig.~\ref{fig:chi-ldos-dop}(b)], consistent with the surface sensitivity of scanning tunneling spectroscopy. As the Fermi level is varied from 83 to 383~meV above the Dirac point, the calculated ratio
$\Delta_{\mathrm{ind}}/\Delta_{\mathrm{Nb}}$ increases from 0.004 to 0.56, spanning the range of experimentally
reported values. In particular, at 283~meV above the Dirac point, we obtain a ratio of 0.34, close to the value of 0.41 estimated from the experimental results of Ref.~\cite{Zang_nanolett_2021}. Nevertheless, differences in the interface structure and the uncertainty in the experimental doping level preclude a direct quantitative comparison.

Nonetheless, valuable physical insights can be gained by comparing qualitative trends and orders of magnitude, as well as by examining how variations in key material properties affect the induced superconductivity. In particular, our results indicate that electron doping can substantially enhance the induced superconducting energy scale. However, the available experiments differ in both carrier density and interface preparation, making it difficult to disentangle the effects of doping from those of interface-specific properties. Systematic measurements as a function of doping for a given interface would therefore provide a valuable test of our predictions.

The temperature dependence provides another point of comparison with experiments. Zang \textit{et al.}~\cite{Zang_nanolett_2021} resolved proximity-induced superconducting features only below approximately 4~K, despite the \ce{Nb} transition temperature of about 9~K. Hlevyack \textit{et al.}~\cite{Hlevyack_nanolett_2025} reported a strong temperature dependence of the superconducting spectral weight, which saturates below approximately 1~K, while modeling the induced gap with the \ce{Nb} transition temperature of 9.3~K. Our calculations show that thermal broadening can strongly reduce the visibility of proximity-induced superconducting features well below the transition temperature of \ce{Nb}. This suggests that the limited temperature range over which these features are observed experimentally may partly reflect thermal broadening rather than a separate superconducting transition in \ce{Bi2Te3}. Indeed, angle-resolved photoemission spectroscopy measurements (ARPES) on Nb/Bi$_2$Se$_3$ heterostructures found an induced superconducting critical temperature that is independent of the Bi$_2$Se$_3$ thickness and coincides, within experimental uncertainty, with that of bulk Nb~\cite{flototto2018superconducting}. 

\begin{figure*}
    \centering
    \includegraphics[width = 1\textwidth]{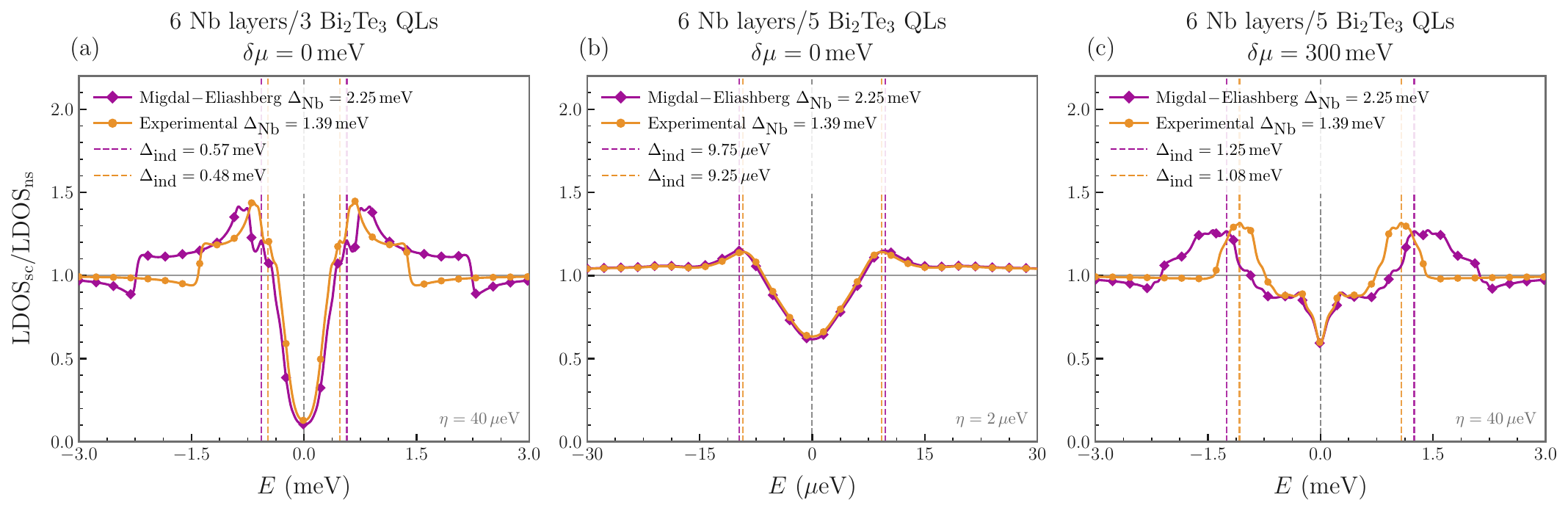}
     \caption{Comparison of layer-resolved local density of states (LDOS) at the outermost \ce{Bi2Te3} QL, calculated using the bulk \ce{Nb} superconducting gap obtained from anisotropic Migdal-Eliashberg calculations ($\Delta_{\mathrm{Nb}}=2.25$~meV) and the  experimental value ($\Delta_{\mathrm{Nb}}=1.39$~meV). The LDOS is normalized to the value obtained in absence of superconductivity ($\mathrm{LDOS}_{\mathrm{ns}}$). (a) 3QL and (b) 5QL heterostructures without doping  ($\delta\mu=0$), and (c) the 5QL heterostructure with  $\delta\mu=300$~meV. The vertical dashed lines indicate the  induced superconducting gaps $\Delta_{\mathrm{ind}}$,  identified from the outer coherence peaks. Both calculations  in each panel use the same numerical broadening $\eta$, as indicated in the figure.}
    \label{fig:ldos-exp-me}
\end{figure*}

Particularly interesting insights emerge from comparing the induced gaps in the outermost \ce{Bi2Te3} QL for two different values of the bulk \ce{Nb} superconducting gap: one obtained from anisotropic ME calculations ($\Delta_{\mathrm{Nb}}=2.25$~meV) and the other extracted from experiments ($\Delta_{\mathrm{Nb}}=1.39$~meV)~\cite{Hlevyack_nanolett_2025}, as shown in Fig.~\ref{fig:ldos-exp-me}. The overestimation of the superconducting gap and critical temperature by ME calculations has been attributed to the absence of spin fluctuations~\cite{Kawamura2020, Mori2024}. Remarkably, while the larger induced gap depends strongly on the pairing potential used to describe bulk \ce{Nb}, the smaller gap is essentially insensitive to it. This contrasting behavior is particularly evident at finite electron doping [Fig.~\ref{fig:ldos-exp-me}(c)], where the two gaps are well resolved and clearly separated in energy.
This observation is consistent with the conventional tunneling model of the SPE, which we briefly summarize here. Within this model, the effective interface coupling $\tilde{\gamma}\propto|\Gamma|^2N_F$ defines an energy scale determined by the interfacial hopping amplitude $\Gamma$ and the normal-state surface DOS of the parent SC at the Fermi level, $N_F$. In the weak-coupling limit, $\tilde{\gamma}\ll\Delta_0$, the induced gap satisfies $\Delta_{\mathrm{ind}}\simeq\tilde{\gamma}$ and is therefore independent of the parent superconducting gap $\Delta_0$ to leading order. Conversely, in the strong-coupling limit, $\tilde{\gamma}\gg\Delta_0$, the induced gap approaches $\Delta_0$, while the normal-state electronic parameters undergo substantial proximity-induced renormalization~\cite{stanescu_prb_2010,sau_prb2010}.

Taken together, the results reported in Figs.~\ref{fig:ldos-300} and~\ref{fig:ldos-exp-me} point to two distinct microscopic mechanisms underlying the induced gaps. The larger gap originates from the strong proximity effect at the interface, favored by the strong interfacial chemical bonding and the large DOS available at the Fermi level. In contrast, the smaller, inner gap is associated with the topological surface states, whose wave functions decay exponentially away from the free surface, resulting in a much weaker effective coupling to the parent SC. This interpretation is further supported by Fig.~\ref{fig:chi-ldos-dop}(b), where only the smaller gap is visible when the Fermi level lies within the bulk band gap of \ce{Bi2Te3}.

These findings have important implications for the first-principles modeling of proximity-induced topological superconductivity. In the weak-coupling regime relevant to the topological surface states, an accurate description of the normal-state electronic structure, which determines the effective interface coupling, is more consequential for predicting the induced superconducting gap than a highly accurate description of the bulk superconducting pairing. This observation provides a further physical justification for treating the two aspects of the problem at different levels of theory~\cite{bau_prr_2026}. Similar considerations apply to materials optimization, where engineering the interface\textemdash for instance, by optimizing the work-function alignment and systematically investigating the role of chemical disorder and atomic intermixing\textemdash may offer a more effective route toward realizing proximity-induced topological superconductivity than selecting SCs with larger bulk gaps. In particular, TIs with smaller bulk band gaps may be advantageous, as their topological surface states generally penetrate deeper into the bulk, thereby enhancing their effective coupling to the parent SC. This strategy, however, requires careful control of finite-thickness effects to avoid unwanted hybridization between opposite surface states and the concomitant opening of a gap at the Dirac point.

\section{Conclusions}
We have developed a multiscale first-principles framework for superconducting heterostructures that bridges microscopic pairing interactions and spatially inhomogeneous superconductivity at finite temperature. Central to our approach is the use of exponentially localized WFs, which provide a common representation for seamlessly integrating first-principles electronic structure, effective pairing interactions extracted from ME theory, self-consistent BdG calculations, and real-space dynamical embedding. Its application to the interface between the conventional SC Nb and the TI Bi$_2$Te$_3$ reveals the coexistence of distinct superconducting energy scales, consistent with two different proximity regimes: a stronger coupling of interfacial and bulk-derived electronic states to the parent SC, and a much weaker effective coupling of the topological surface states. Remarkably, the superconducting energy scale associated with the latter is nearly insensitive to the magnitude of the parent superconducting gap, highlighting the central role of the normal-state electronic structure in determining proximity-induced superconductivity. Electron doping substantially enhances the spatial penetration of superconducting correlations by introducing extended electronic states at the Fermi level, while thermal broadening can obscure superconducting signatures in tunneling spectra well below the critical temperature of the parent SC. Comparison with recent experiments provides a microscopic perspective on the different superconducting signatures reported for this material platform and highlights the interplay between carrier density, interfacial electronic structure, and temperature. Beyond the specific heterostructures investigated here, our findings suggest that engineering electronic hybridization, band alignment, and the spatial character of topological surface states may be more consequential than increasing the intrinsic superconducting gap of the parent material. By retaining an atomistic description while accessing mesoscopic length scales, our framework opens the way to first-principles investigations of structurally complex superconducting heterostructures, including lattice-mismatched and incommensurate interfaces, as well as a microscopic assessment of the effects of disorder, defects, and chemical intermixing. These developments will be instrumental in bridging the gap between idealized theoretical models and experimentally realized superconducting interfaces, paving the way for first-principles predictions to guide the design of superconducting quantum materials and devices.

\section{Computational Methods\label{sec:methods}}
\subsection{First-principles calculations and electron--phonon coupling}

All DFT and density-functional perturbation theory (DFPT) calculations are performed using the \textsc{Quantum ESPRESSO} package~\cite{Giannozzi_2009, Giannozzi_2017, Giannozzi_2020}. We employ the Perdew--Burke--Ernzerhof parametrization of the generalized gradient approximation~\cite{Perdew1996} and optimized norm-conserving Vanderbilt pseudopotentials~\cite{ONVC2013} from the PseudoDojo library~\cite{VANSETTEN201839}. We use a plane-wave kinetic energy cutoff of 80~Ry for all calculations.

For bulk \ce{Nb}, we calculate the dynamical matrices and the linear variation of the self-consistent potential within DFPT on an $8\times8\times8$ $q$-point mesh, using the charge density obtained on a $16\times16\times16$ $k$-point mesh without spin--orbit coupling. We construct nine MLWFs~\cite{Marzari1997,marzari_prb2012,marrazzo_rmp_2024} using $s$, $p$, and $d$ atomic orbitals as initial projections. The disentanglement based on energy windows and the subsequent spread minimization~\cite{Souza2001} are performed using the \textsc{Wannier90} code~\cite{Pizzi_2020}.

We solve the anisotropic full-bandwidth ME equations
using the EPW code~\cite{lee2023electron}. The electronic
eigenenergies, phonon frequencies, and electron-phonon
matrix elements are interpolated onto
$72\times 72\times 72$ $k$- and $q$-point meshes.
We consider electronic states within an energy window
of $\pm 0.5$~eV around the Fermi level and describe
the screened Coulomb repulsion using an effective
Coulomb pseudopotential $\mu_{\mathrm{C}}^*=0.24$.
For the intermediate representation (IR)
basis~\cite{Mori2024}, we use $\Lambda=10^6$ and
$\epsilon_{\mathrm{IR}}=10^{-8}$, resulting in 96
fermionic and 97 bosonic Matsubara frequency
sampling points.

For the \ce{Nb}/\ce{Bi2Te3} heterostructures, we perform DFT calculations including spin-orbit coupling on an $12\times12\times1$ $k$-point mesh. A vacuum region of 30~\AA{} is included along the direction perpendicular to the interface to minimize interactions between periodic images. As initial projection functions for constructing the WFs, we use \ce{Nb} $d$ orbitals and three interstitial $s$-like orbitals per \ce{Nb} atomic planes, together with \ce{Bi} and \ce{Te} $p$ orbitals. The resulting spinor Wannier basis contains 378 and 438 WFs for the 3QL and 5QL heterostructures, respectively. For both heterostructures, we apply a dipole correction along the out-of-plane direction to remove the artificial electric field in the vacuum region arising from the periodic repetition of the asymmetric slabs.

Following Ref.~\cite{Binggeli1999}, we calculate the work function of the isolated slabs by aligning the macroscopic average of the electrostatic potential in the bulk-like region of the slab with that of a corresponding bulk system,
\begin{equation}
    \Phi =
    \overline{V}_{\mathrm{vac}}
    -
    \left[
    \overline{V}_{\mathrm{slab}}
    +
    \left(
    E_{\mathrm{F}}^{\mathrm{bulk}}
    -
    \overline{V}_{\mathrm{bulk}}
    \right)
    \right],
    \label{eq:workfunction}
\end{equation}
where $\overline{V}_{\mathrm{vac}}$ and $\overline{V}_{\mathrm{slab}}$ are the macroscopic averages of the electrostatic potential in the vacuum and bulk-like regions of the slab, respectively, while $E_{\mathrm{F}}^{\mathrm{bulk}}$ and $\overline{V}_{\mathrm{bulk}}$ are the Fermi energy and the macroscopic averages of the electrostatic potential obtained from the corresponding bulk calculation. For the work-function calculations, we use the same in-plane lattice parameter as in the heterostructures, such that the isolated \ce{Nb}(111) slab is strained. We optimize the atomic positions of the isolated six layer \ce{Nb}(111) slab and the 3 and 5QL \ce{Bi2Te3} slabs prior to calculating their work functions. We employ $16\times16\times16$ and $12\times12\times12$ $k$-point meshes for bulk \ce{Nb} and \ce{Bi2Te3}, respectively, and a $12\times12\times1$ $k$-point mesh for all slab calculations, with a vacuum thickness of 30~\AA.

\subsection{Brillouin-zone sampling for self-consistent Wannier--BdG calculations}\label{sec:montecarlosampling}

To reduce the computational cost of the self-consistent Wannier--BdG calculations, we evaluate the BZ average of the anomalous density using Monte Carlo importance sampling. We draw candidate $k$-points uniformly from the BZ and accept them with probability
\begin{equation}
\alpha(\mathbf{k})
=
\exp\left[-\frac{d(\mathbf{k})}{\sigma}\right],
\qquad
d(\mathbf{k})
=
\min_n |\varepsilon_{n\mathbf{k}}|,
    \label{eq:mc-accept}
\end{equation}
where $\varepsilon_{n\mathbf{k}}$ are the eigenvalues of the normal-state Wannier Hamiltonian $H_{\mathrm{NS}}(\mathbf{k})$, measured relative to the chemical potential, and $\sigma$ controls the width of the sampled energy region around the Fermi level.

To compensate for the nonuniform sampling, we assign each accepted point $k_j$ the importance weight
\begin{equation}
    w_j =
    \frac{1}{N_{\mathrm{prop}}\alpha(\mathbf{k}_j)},
    \label{eq:mc-weight}
\end{equation}
where $N_{\mathrm{prop}}$ is the total number of proposed points. We evaluate the BZ average of the anomalous density by summing the contributions from the accepted $k$-points with their corresponding weights.

For both the 3QL and 5QL heterostructures, we perform the self-consistent Wannier--BdG calculations using $10^4$ Monte-Carlo sampled $k$-points, a Debye energy cutoff of $\omega_{\mathrm{D}}=24$~meV, and a temperature of $k_{\mathrm{B}}T=10^{-10}$~eV, corresponding to the zero-temperature limit. We initialize the pairing potential in the \ce{Nb} region with the bulk \ce{Nb} gap at zero temperature and set it to zero in the \ce{Bi2Te3} region. We calculate the layer-resolved singlet and triplet anomalous densities using the converged pairing potential and the same $k$-points and integration weights employed in the self-consistent calculations. 

\subsection{Local density of states calculations}
\label{sec:methods-ldos}

For the LDOS calculations, both with and without embedding, we employ a momentum-sampling scheme that concentrates the $k$-points near the Fermi contours. Since the low-energy spectral weight in the \ce{Bi2Te3} layers is concentrated near these contours, we restrict the BZ sampling to narrow annular regions around each Fermi contour. Owing to the steep band dispersion near the Fermi level, resolving the small superconducting energy scales would require a prohibitively dense uniform $k$-point mesh. For each Fermi contour, we determine the Fermi wavevectors along the $\Gamma$--M and $\Gamma$--K directions and interpolate the angular dependence using the lowest-order nonconstant harmonic compatible with the $C_{3v}$ and time-reversal symmetries of the \ce{Bi2Te3}(111) surface,
$k_{\mathrm{F}}(\theta)=k_0+k_6\cos(6\theta)$,
which accounts for the hexagonal warping of the Fermi contours~\cite{fu2009hexagonal,chen2009}.

We choose the radial extent of each annular region such that the corresponding electronic energy range extends beyond the energy window considered in the LDOS calculations. The radial spacing is chosen such that the change in band energy between adjacent radial sampling points is smaller than the broadening parameter $\eta$. We perform the BZ integration in polar coordinates, assigning each $k$-point a weight proportional to the corresponding area element $\rho\,\Delta\rho\,\Delta\theta$, where $\rho=|\mathbf{k}|$ and $\theta$ is the polar angle around $\Gamma$.

For the finite-slab Wannier--BdG results, we apply Lorentzian broadening during post-processing, using $\eta=0.03$~meV for the middle \ce{Nb} layer in both heterostructures and $\eta=0.006$ and $0.002$~meV for the outermost \ce{Bi2Te3} QL in the 3QL and 5QL heterostructures, respectively. The different broadening parameters are chosen according to the characteristic superconducting energy scales in each region. In particular, smaller values of $\eta$ are required to resolve the coherence peaks associated with the much smaller induced gaps in the \ce{Bi2Te3} films, especially in the 5QL heterostructure.

\subsection{Embedding and spectral calculations}
For the embedding calculations, we construct a basis of 96 spinor MLWFs for each \ce{Nb} PL. We calculate the surface Green's function using a convergence threshold of $10^{-12}$ for the effective nearest-neighbour interactions in the L\'opez-Sancho scheme.

For the embedding calculations, we extract the effective pairing interaction from bulk \ce{Nb}(111) using MLWFs, obtaining $V=-4.09$~eV. We follow the same procedure as in the finite-slab calculations, where projection-only WFs are used instead. The Debye energy cutoff is identical in both calculations. 

We evaluate the pairing potential self-consistently using a uniform $48\times48$ in-plane $k$-point mesh. At the lowest temperature considered ($k_{\mathrm{B}}T=10^{-4}$~eV), the Debye energy cutoff retains 76 Matsubara frequencies. Starting from a uniform bulk \ce{Nb} gap in the
superconducting region, only a few self-consistent
iterations are required to reduce the relative change
in the layer-resolved pairing potential to below 0.03\%.

For the LDOS calculations, we employ the momentum-sampling scheme described in Sec.~\ref{sec:methods-ldos} and evaluate the retarded Green's function $G(\mathbf{k},\omega+i\eta)$ on the real-frequency axis. We use a Lorentzian broadening of $\eta=0.040$~meV and sample 601 equally spaced energy points over the interval $[-3,3]$~meV. For the undoped 5QL heterostructure, we increase the energy resolution to resolve the much smaller induced superconducting energy scale, using a broadening of $\eta=0.002$~meV and an energy spacing of $0.25~\mu$eV over the interval $[-30,30]~\mu$eV.

\section*{Acknowledgments}
M.D. acknowledges support from PNRR DM 118/2023 Investimento M4C1 3.4 T1, which is funded by the European Union—NextGenerationEU. M.D. acknowledges partial support from a MARVEL INSPIRE visiting PhD Fellowship; the NCCR MARVEL, a National Centre of Competence in Research, is funded by the Swiss National Science Foundation (grant number 205602).
A.M. acknowledges partial support from the European Commission through the Centre of Excellence
“MaX - Materials Design at the Exascale” (HORIZON-EUROHPC).
The authors acknowledge CINECA, under the ISCRA initiative and the CINECA-SISSA and CINECA-UniTS agreements, for the availability of high-performance computing resources and support, including simulation time on Leonardo.

The views and opinions expressed are solely those of the authors and do not necessarily reflect those of the European Union, nor can the European Union be held responsible for them.

\section*{Data Availability}
The data supporting the findings of this study are available upon reasonable request and will be made publicly available in the Materials Cloud Archive at the time of publication.

\section*{AI Use Disclosure}
ChatGPT (OpenAI, GPT-6.2) was used to refine the language of selected parts of the manuscript and the cover letter, identify potential gaps or ambiguities in the scientific reasoning, and check the mathematical consistency of selected steps in derivations developed by the authors. The authors directed its use, critically evaluated and independently verified its suggestions, and take full responsibility for the scientific accuracy, interpretation, and content of the manuscript. No research data or computational results were generated using AI.
Claude (Anthropic, Opus 5) was used to assist with code refinement and computational optimization of selected portions of the  implementation developed by the authors.

\appendix

\section{Suppression of finite-size effects through real-space embedding}\label{app:finite-size}

\begin{figure*}
    \centering
     \includegraphics[width=0.85\textwidth]{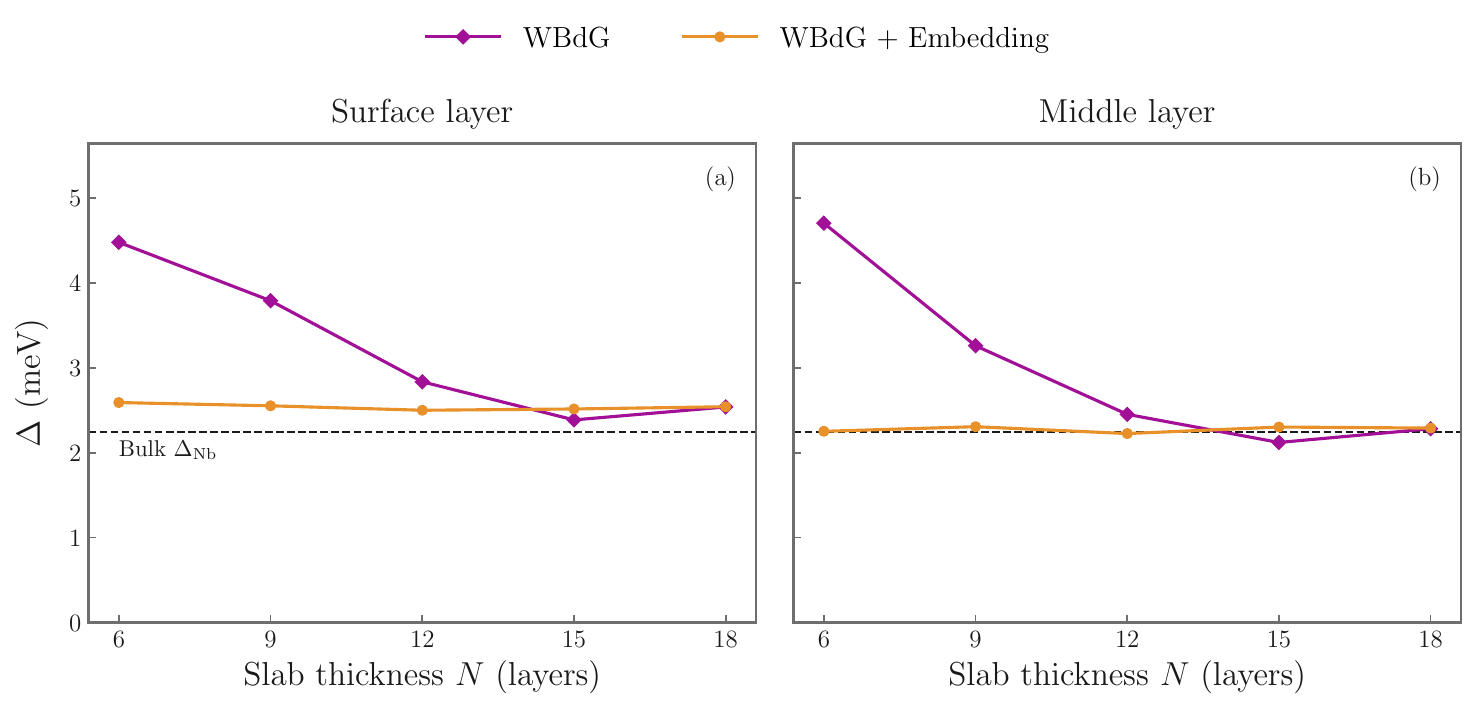}
    \caption{Thickness dependence of the self-consistent pairing potential $\Delta$ in the (a) surface and (b) middle layers of \ce{Nb}(111) slabs, calculated using the Wannier--BdG approach with and without embedding. $N$ denotes the number of layers in the slab. The horizontal dashed line indicates the bulk Nb pairing potential $\Delta_{\mathrm{Nb}}$. The inclusion of embedding substantially reduces the dependence of the pairing potential on the slab thickness.
}
    \label{fig:delta_vs_thickness}
\end{figure*}

We examine the thickness dependence of the superconducting pairing potential in \ce{Nb}(111) by considering slabs containing 6, 9, 12, 15 and 18 atomic layers. For each slab thickness, we perform first-principles calculations both with and without real-space embedding. First, we perform DFT calculations without spin-orbit coupling on a $12\times12\times1$ $k$-point mesh. A vacuum region of 30~\AA{} is included along the direction perpendicular to the slab, and the atomic positions are relaxed for each slab thickness. We construct MLWFs by using \ce{Nb} $d$ orbitals and three interstitial $s$-like orbitals per atomic planes as initial projections. For the self-consistent Wannier--BdG calculations without embedding, we use $2\times10^4$ Monte-Carlo sampled $k$-points. For the calculations with embedding, we determine the pairing potential self-consistently using a uniform $48\times48$ in-plane $k$-point mesh and 76 Matsubara frequencies within the Debye energy cutoff at $k_{\mathrm{B}}T=10^{-4}$~eV.

Figure~\ref{fig:delta_vs_thickness} shows the magnitude of the self-consistent superconducting pairing potential at the surface and middle layers as a function of slab thickness. Without embedding, the pairing potential exhibits a strong dependence on slab thickness, particularly for the thinnest slabs, where its magnitude is considerably larger than the bulk value. In contrast, with real-space embedding, the pairing potential at both the surface and middle layers remains nearly independent of slab thickness, even for the six-layer slab. These results demonstrate that real-space embedding substantially reduces finite-size effects, allowing us to describe the superconducting properties of macroscopic substrates without explicitly increasing the slab thickness.

\bibliography{biblio}
\end{document}


\title{Supplemental Material for\\
``Multiscale First-Principles Framework for Superconductivity at Finite Temperature''}

\newcommand{\units}{Dipartimento di Fisica, Universit\`a di Trieste, I-34151 Trieste, Italy}
\newcommand{\sissa}{Scuola Internazionale Superiore di Studi Avanzati (SISSA), I-34136 Trieste, Italy} 
\newcommand{\theos}{Theory and Simulation of Materials (THEOS), and National Centre for Computational Design and Discovery of Novel Materials (MARVEL), \'Ecole Polytechnique F\'ed\'erale de Lausanne, CH-1015 Lausanne, Switzerland}
\newcommand{\psiaffil}{PSI Center for Scientific Computing, Theory and Data, 5232 Villigen PSI, Switzerland}
\newcommand{\cnr}{Istituto Nanoscienze – CNR, S3, Via G. Campi 213/A, Modena, Italy}
\newcommand{\camb}{Theory of Condensed Matter, Cavendish Laboratory, University of Cambridge, Cambridge CB3 0US, United Kingdom}

\author{Mitra Dowlatabadi}
\email{mitra.dowlatabadi@phd.units.it}
\affiliation{\units}
\author{Nicolas Baù}
\affiliation{\units}
\affiliation{\sissa}
\author{Junfeng Qiao}
\affiliation{\psiaffil}
\author{Andrea Ferretti}
\affiliation{\cnr}
\author{Nicola Marzari}
\affiliation{\camb}
\affiliation{\theos}
\affiliation{\psiaffil}
\author{Antimo Marrazzo}
\email{amarrazz@sissa.it}
\affiliation{\sissa}

\maketitle

\section{Layer-resolved spectral density of N\lowercase{b}/B\lowercase{i}$_2$T\lowercase{e}$_3$  heterostructures}

To complement the layer-resolved LDOS presented in the main text, we calculate the momentum-resolved spectral density of selected \ce{Bi2Te3} QLs along the $M$--$\Gamma$--$K$ path using a Gaussian broadening of 0.068~eV.

\begin{figure}
    \centering
    \includegraphics[width=1\textwidth]{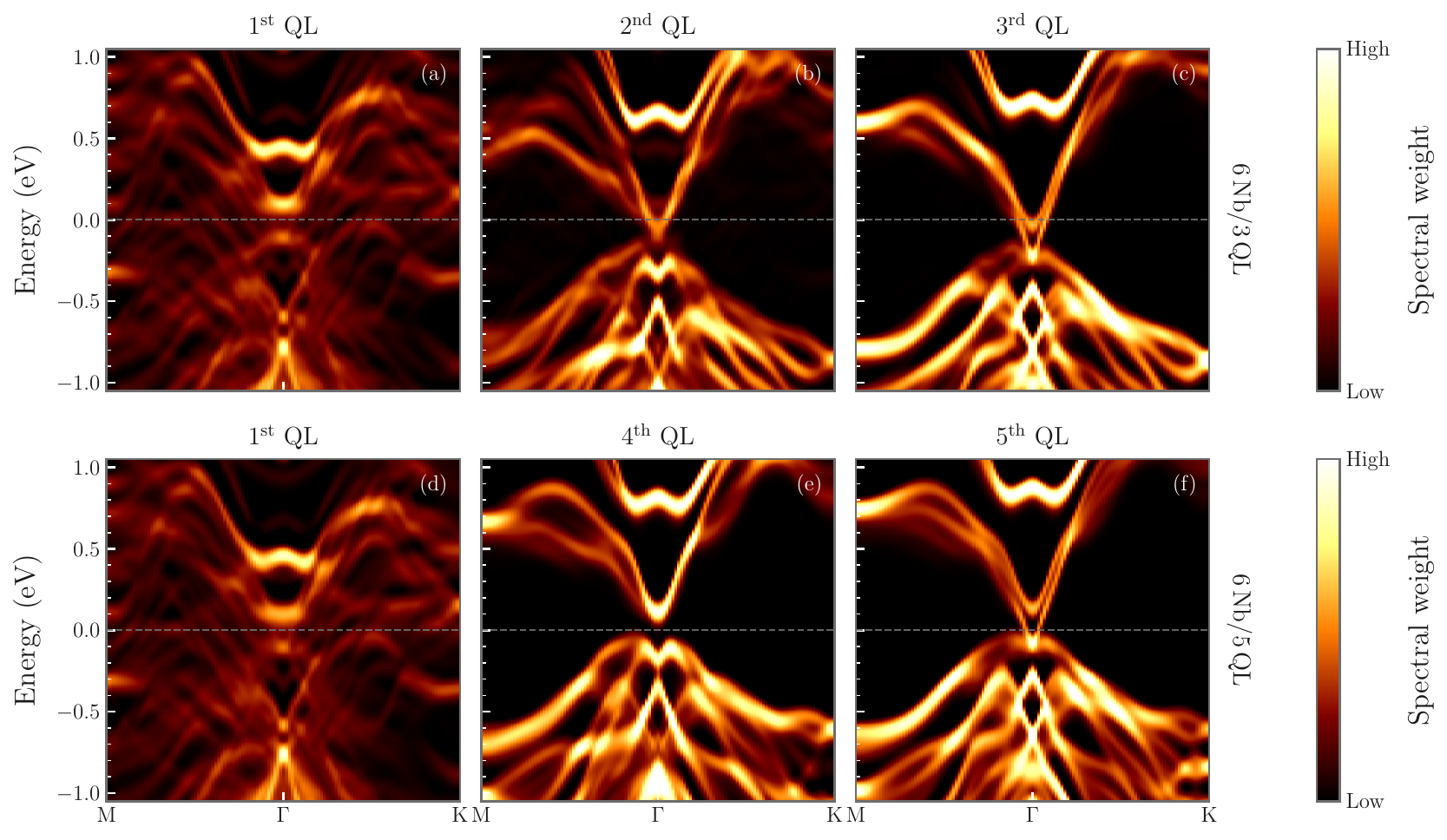}
    \caption{Layer-resolved spectral densities along the  $M$--$\Gamma$--$K$ path for the \ce{Nb}/\ce{Bi2Te3} heterostructures in the normal state. Panels (a)--(c) show the first, second, and third QLs of the 3QL heterostructure, while panels (d)--(f) show the first, fourth, and fifth QLs of the 5QL heterostructure, respectively. The QLs are numbered starting from the \ce{Nb}/\ce{Bi2Te3} interface. All panels within each row share the same color scale. The horizontal dashed lines indicate the corresponding Fermi levels, set to zero.}
    \label{fig:kresolved}
\end{figure}

As shown in Fig.~\ref{fig:kresolved}, the first QL in both heterostructures exhibits a metallic spectrum due to its strong hybridization with \ce{Nb}. Away from the interface, the characteristic electronic structure of \ce{Bi2Te3} gradually recovers, with Dirac-like surface states emerging at the outermost QLs. In the 5QL heterostructure, the fourth QL exhibits a strongly suppressed spectral weight around the Fermi level, indicating the recovery of the insulating character in the interior of the film. In contrast, finite spectral weight around the Fermi level is present in all QLs of the 3QL heterostructure.
\section{Comparison of DFT and Wannier-interpolated band structures}

\begin{figure}
    \centering
    \includegraphics[width=0.85\textwidth]{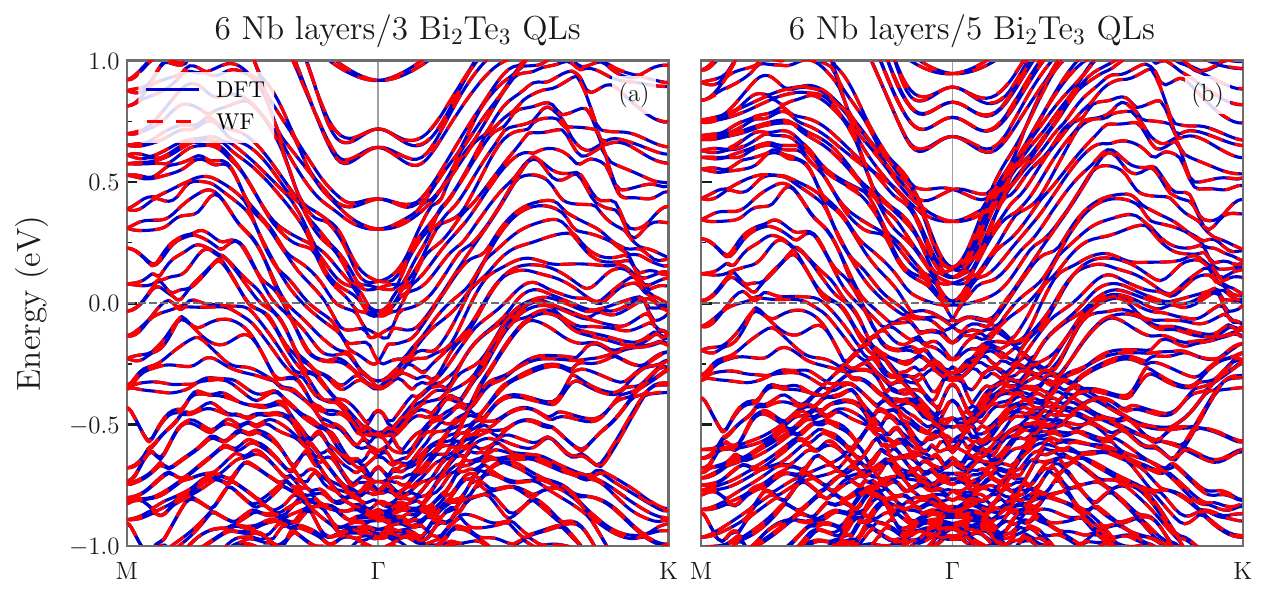}
    \caption{Comparison of the electronic band structures obtained from DFT (solid blue lines) and Wannier interpolation using projected Wannier functions (dashed red lines) for (a) 6 \ce{Nb} layers/3 \ce{Bi2Te3} QLs and (b) 6 \ce{Nb} layers/5 \ce{Bi2Te3} QLs along the $M$--$\Gamma$--$K$ path. In each panel, the energies are referenced to the corresponding Fermi level, set to zero.}
    \label{fig:band-wan-dft}
\end{figure}

Figure~\ref{fig:band-wan-dft} compares the DFT and Wannier-interpolated band structures of the 3QL and 5QL heterostructures. We construct the WFs using the projection method with disentanglement \cite{Souza2001}, without minimizing the Wannier spreads. The details of the Wannierization procedure are provided in the Computational Methods section of the main text.

For both heterostructures, the Wannier-interpolated bands show very good agreement with the DFT bands, particularly in the vicinity of the Fermi level. This agreement confirms that the Wannier Hamiltonians accurately reproduce the low-energy electronic structure relevant to the subsequent superconducting calculations.

\bibliography{biblio}